\documentclass[12pt]{article}

\usepackage{slashed}
\usepackage{times}
\usepackage{a4wide}
\usepackage{graphicx}
\usepackage[dvipsnames]{xcolor}
\usepackage{amsmath}
\usepackage{amssymb}
\usepackage{dsfont}
\usepackage{siunitx}
\usepackage{physics}
\usepackage{braket}
\usepackage{booktabs}

\usepackage{jheppub}
\usepackage{subcaption}
\usepackage[nameinlink]{cleveref}

\AtBeginDocument{\RenewCommandCopy\qty\SI}

\newcommand{\lt}{\left}
\newcommand{\rt}{\right}

\newcommand{\eq}[1]{Eq.~(\ref{#1})}
\newcommand{\eqsand}[2]{Eqs.~(\ref{#1}) and (\ref{#2})}

\newcommand{\tev}{\,\mbox{TeV}}
\newcommand{\imag}{\mbox{Im\,}}
\renewcommand{\real}{\mbox{Re\,}}
\newcommand{\Bbar}{\bar{B}}
\newcommand{\bbd}{\ensuremath{B_d\!-\!\Bbar{}_d\,}}
\newcommand{\bbs}{\ensuremath{B_s\!-\!\Bbar{}_s\,}}
\newcommand{\bbq}{\ensuremath{B_q\!-\!\Bbar{}_q\,}}
\newcommand{\bb}{\ensuremath{B\!-\!\Bbar{}\,}}
\newcommand{\bbm}{\bb\ mixing}

\newcommand{\bbmq}{\bbq\ mixing}
\newcommand{\fig}[1]{Fig.~\ref{#1}}

\newcommand{\dm}{\ensuremath{\Delta M}}
\newcommand{\dg}{\ensuremath{\Delta \Gamma}}
\newcommand{\dbo}{\ensuremath{|\Delta B|=1}}
\newcommand{\dbt}{\ensuremath{|\Delta B|=2}}

\Crefname{equation}{Eq.}{Eqs.}
\Crefname{figure}{Fig.}{Figs.}
\Crefname{tabular}{Tab.}{Tabs.}

\allowdisplaybreaks

\hypersetup{%
  colorlinks=true, linktocpage=true, pdfstartpage=1, pdfstartview=FitV,
  breaklinks=true, pageanchor=true,
  pdfpagemode=UseNone,
  plainpages=false, bookmarksnumbered, bookmarksopen=true, bookmarksopenlevel=1,
  hypertexnames=true, pdfhighlight=/O,
  urlcolor=RoyalBlue, linkcolor=ForestGreen, citecolor=RoyalBlue,
  pdftitle={Chromoelectric BSM effects in B--Bbar mixing and rare B decays},
  pdfauthor={Martin Lang, Ulrich Nierste, Pascal Reeck},
  pdfsubject={},
  pdfkeywords={},
  pdfcreator={pdfLaTeX},
  pdfproducer={LaTeX with hyperref}
}

\title{Chromoelectric BSM effects in $\mathbf{B}$--$\mathbf{\bar{B}}$ mixing and rare $\mathbf{B}$ decays}
\preprint{P3H-26-116, TTP26-052, SI-HEP-2026-39}

\author[a]{Martin Lang,}
\author[b]{Ulrich Nierste,}
\author[b]{Pascal Reeck}

\affiliation[a]{Theoretische Teilchenphysik, Physik Department, Universit\"{a}t Siegen, Walter-Flex-Str. 3, D-57068 Siegen, Germany,\\
and Cluster of Excellence ``Color meets Flavor,''
Universit\"{a}t Siegen, D-57068 Siegen, Germany}
\affiliation[b]{Institut f{\"u}r Theoretische Teilchenphysik,
  Karlsruhe Institute of Technology (KIT), 76128 Karlsruhe, Germany}

\emailAdd{martin.lang@uni-siegen.de}
\emailAdd{ulrich.nierste@kit.edu}
\emailAdd{pascal.reeck@web.de}

\abstract{Loops with heavy coloured particles can induce new effective
  gluon couplings to $\bar b d$ and $\bar b s$ currents. These
  contributions modify the coefficients of the chromomagnetic operators
  $Q_{8}^{(\prime)}\equiv \bar q_{L,R} \sigma_{\mu\nu} T^a b_{R,L}
  G^{\mu\nu,a}$ and the chromoelectric operators
  $Q_{\rm ce}^{q\, L,R} \equiv \bar q_{L,R} \gamma_\nu T^a b_{L,R}
  D_\mu^{ab} G^{b\, \mu\nu}$ for $q=d$ or $q=s$. We show that the latter
  modify the \bb\ decay matrix and can be probed with the
  measurements of the width differences $\dg_q$ and the CP asymmetries
  in flavour-specific decays $a_{\rm fs}^q$ and study generic NP contributions to the chromoelectric operator with right-handed $b$-quark. 
  The constraints on the corresponding Wilson coefficient found from the well-measured  $\dg_s$ and the projected future LHCb bounds on $a_{\rm fs}^q$ 
  are competitive with those from hadronic rare charmless $B$ decays and the lifetime ratio $\tau(B_s)/\tau(B_d)$.
  In concrete UV completions one encounters correlations with other observables and typically finds the mass difference $\dm_q$ of the \bbq\ system and the CP-violating measure $\sin (2\beta_{(s)})$ more constraining than  $\dg_q$ and $a_{\rm fs}^q$. We discuss two UV models, one of which suppresses the NP effects in these quantities efficiently while still permitting measurable effects in     $a_{\rm fs}^d$. The other UV model is instead insensitive to 
  $\dm_q$ and $\sin (2\beta_{(s)})$ and complies with the  model-independent study. 
  }

\date{}

\begin{document}

\maketitle

\section{Introduction}

\begin{figure}[t]
  \centering
  \includegraphics[height=3cm]{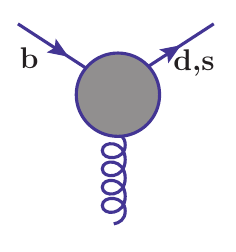} \hspace{20mm}  
  \includegraphics[height=3cm]{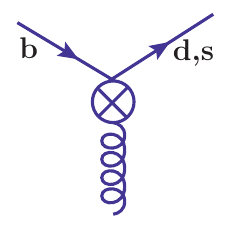}\hspace{20mm}  
   \includegraphics[height=2.5cm]{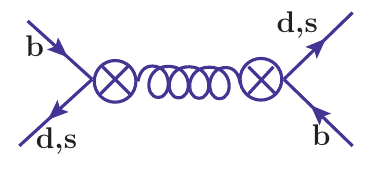} 
  \caption{Left: generic new physics modifying the flavour-changing
    quark-gluon vertex. Middle: one-gluon vertex of the
    chromoelectric operator
    $Q_{\rm  ce}^{d,s\, L,R}$, which furthermore has two-gluon and three-gluon
    vertices. Right: contribution to \bbm. \label{fig:diags1} 
  }
~\\[-3mm]\hrule  
\end{figure}

\bbmq\ involves two fundamental quantities, the off-diagonal elements
$M_{12}^q$ and $\Gamma_{12}^q$ of the $2\times 2$ mass and decay
matrices, respectively. They determine the mass and width differences
between the meson eigenstates and the CP asymmetry in flavour-specific decays
$a_{\rm fs}^q$ for the two \bbq\ systems with $q=d$ or $q=s$. The
corresponding relations read
\begin{align}\label{eq:definitionmixingobservables}
 \dm_q &=\, 2 |M_{12}^q|\,, \qquad   
  \dg_q =\, - \dm_q \, \real \frac{\Gamma_{12}^q}{M_{12}^q}\,, \qquad   
  a_{\rm fs}^q =\, \imag \frac{\Gamma_{12}^q}{M_{12}^q} \,,
\end{align}  
up to negligible corrections of order $(\dg_q/\dm_q)^2$. Here we have used the usual
sign conventions $\dm_q=M_H-M_L>0$ and
$\dg_q=\Gamma_L-\Gamma_H$  with $M_{H,L}$ and
$\Gamma_{H,L}$ denoting masses and widths of the
two mass eigenstates of the \bbq\ system.
$M_{12}^q$ is
known to be very sensitive to physics beyond the Standard Model (BSM)
associated with very heavy particle masses and there are many studies
of various BSM models in the literature. Conversely, $\Gamma_{12}^q$
has been considered in studies in BSM models with new light particles 
appearing in the final states of $B$ decays, see e.g.\
Refs.~\cite{Alonso-Alvarez:2021qfd,Miro:2024fid}.
In this paper we show that
$\Gamma_{12}^q$ and $a_{\mathrm{fs}}^q$ can be sensitive to heavy BSM physics as well,
considering a class of models in which heavy coloured particles modify
the $\bar q$-$b$-$g$ couplings as depicted in \Cref{fig:diags1}.
The corresponding four form factors are
\begin{align}
  m_b \bar v_q \sigma_{\mu\nu} P_L T^a u_b \, p^\mu,
  &\qquad\qquad
    \bar v_q \gamma_{\mu} P_L T^a u_b \,
    \lt[ p^2 g^{\mu\nu} - p^\mu
    p^{\nu}\rt] \label{eq:ff}
\end{align}
and the analogous expressions with $P_L\to P_R$.  Here the light
quark mass has been set to zero and $\nu, a$ are Lorentz and colour
index of the gluon field $A^{\nu\, a}$, respectively.  $p^\mu$ is the
gluon momentum and $T^a$ is the SU(3) generator; $v_q$ and $u_b$ are
quark spinors. 

The interactions in \eq{eq:ff} arise from the effective  \dbo\ operators
\begin{alignat}{8}
  & Q_8^q
  &&=&& -\frac{g_s}{16\pi^2} m_b \, \bar{q}_L \sigma^{\mu \nu} T^a b_R \, G_{\mu\nu}^a\,,
           && \qquad &&
 Q_8^{q\prime}   &&\;=\;&&
           -\frac{g_s}{16\pi^2} m_b \, \bar{q}_R \sigma^{\mu \nu} T^a b_L \, G_{\mu\nu}^a\,,
           \label{eq:defcm}\\
  & Q_{\rm ce}^{q\, L} &&\equiv \; &&\bar q_L \gamma_\nu T^a b_L D_\mu^{ab} G^{b\,
  \mu\nu}, &&\qquad &&
Q_{\rm ce}^{q\, R} &&\; \equiv\;&&  \bar q_R \gamma_\nu T^a b_R D_\mu^{ab} G^{b\,
  \mu\nu}. \label{eq:defce}
\end{alignat}
\Cref{eq:defcm} shows the chromomagnetic penguin operator $ Q_8$ of the Standard
Model (SM) and its chirality-flipped counterpart $
Q_8^\prime$.\footnote{The signs of these operators comply with the
  covariant derivative $D_\mu =
  \partial_\mu - i g T^a A^a_\mu$, so that the Feynman rule for the
  fermion-gluon vertex is $i g T^a$ and correspond to the usual
  negative SM coefficient $C_8^{\rm SM}$.}
We set the light quark mass $m_q$ to zero. The chromoelectric operators
in \Cref{eq:defce} are also called \emph{(chromo-)monopole operators} or
\emph{chromo anapole
moment} \cite{Kao:1996hm}. The flavour-conserving operator   
$\bar b \gamma_\nu T^a b D_\mu^{ab} G^{b\, \mu\nu}$ is 
referred to as \emph{Darwin term} \cite{Wilets:1984ev}.

These operators are usually traded for
\begin{equation}
  Q_4^{q}   \, =\,
    \bar{q}_L \gamma_{\mu} T^a b_L \sum_{q^\prime} \bar{q}^\prime\gamma^{\mu} T^a q^\prime\,, 
    \qquad
  Q_4^{q\,\prime}   \, =\,
    \bar{q}_R \gamma_{\mu} T^a b_R \sum_{q^\prime} \bar{q}^\prime\gamma^{\mu} T^a q\,, \label{q4}
 \end{equation}
which are related to $Q_{\rm ce}^{(\prime)}$ by the equation of motion (EOM)
for the gluon field strength tensor $G^{b\,
  \mu\nu}$ \cite{Simma:1993ky} as
\begin{equation}
 Q_{\rm ce}^{q\, L(R)} \, =\, - g_s Q_4^{(\prime)} + \mbox{unphysical
   operators only needed as counterterms.} \label{eq:eom}  
\end{equation}
The Feynman rule of the one-gluon vertex
of $Q_{\rm ce}^{(\prime)}$ is proportional to
$\gamma_\nu T^a \, \lt( p^2 g^{\mu\nu} -p^\mu p^\nu \rt)$, where $p$ is
the gluon momentum. If the gluon is connected to a quark line, the 
term in brackets cancels with the gluon propagator, leading to a local
contribution equivalent to the one found from $Q_4^{(\prime)} $. This
is the diagrammatical explanation of \Cref{eq:eom} at leading order of QCD.
In Ref.~\cite{Simma:1993ky} it is explained how \Cref{eq:eom} works at higher orders.

Thus the new physics (NP) contribution matching onto $Q_{\rm ce}^{q\, L(R)}$
enters $C_4^{q(\prime)}$ at some high scale $M_{\rm NP}={\cal O}(1\tev)$, where
$M_{\rm NP}$ is the largest mass of the particles contributing to the
blob in \Cref{fig:diags1}. In $\abs{\Delta B}=2$ processes there is another
contribution which cannot be described by $C_4^q$, depicted in the right
diagram of \Cref{fig:diags1}. This contribution corresponds to a contact
term feeding into $|\Delta B|=2$ coefficients when $Q_{\rm ce}^{q\, L(R)}$
is eliminated from the operator basis in favour of $Q_4^{(\prime)}$
\cite{Simma:1993ky}.

An important feature of new physics in the chromoelectric $b$-$q$-gluon
vertex is that its contribution to $M_{12}^q$ is power suppressed. The contributions shown in the right diagram of \Cref{fig:diags1} scale as $m_b^2/M_{\rm NP}^4$ and the interference diagrams with SM particles scale as $m_b^2/(M_{\rm NP}^2 M_W^2)$, while the contribution to $C_4^q$ scales as
$1/M_{\rm NP}^2$. For this reason $\Gamma_{12}^q$ and thus $a_{\rm fs}^q$ can be sensitive to
this kind of new physics which may evade the otherwise stringent bounds
from $M_{12}^q$.

The purpose of this paper is two-fold: We first want to demonstrate that
$\Gamma_{12}^q$ can probe heavy new physics in a complementrary
way to $M_{12}^q$ and exemplify this with  $ Q_{\rm ce}^{q\, R}$,
whose impact on $M_{12}^q$ is highly suppressed. Our second
objective is the phenomenology of $Q_{\rm ce}^{q\, R}$ which has not
received much attention in the literature so far. The paper is organised
as follows: In \Cref{sec:hamiltonians} we describe the structure of the effective $\abs{\Delta B} = 1$ and $\abs{\Delta B} = 2$ Hamiltonians with additional new physics in the $Q_{\rm ce}^{q\, R}$ vertex before examining its impact on observables in the following section. \Cref{sec:pheno_generic} contains a discussion of the phenomenological implications which comprise the main result of this paper. Finally we present some UV completions that lead to an effective chromoelectric vertex in \Cref{sec:uv_completion} before reaching a conclusion in \Cref{sec:conclusion}.

\section{Effective Hamiltonians with new physics in the coefficient of the chromoelectric operator\label{sec:hamiltonians}}

\subsection[\texorpdfstring{${|\Delta B| =1}$}{|Delta B| = 1} Hamiltonian]{\texorpdfstring{$\mathbf{|\Delta B| =1}$}{|Delta B| = 1} Hamiltonian}
\label{sec:dbo_hamiltonian}

We examine generic heavy new physics entering the $b$-$q$-gluon vertex that can be described in terms of dimension-6 operators. For this purpose we introduce the effective \dbo{} Hamiltonian,
\begin{equation}
\begin{split}
    \mathcal{H}_{\textrm{eff}}^{|\Delta B|=1} 
	&=  \frac{4G_F}{\sqrt{2}}  \left[
	-\, \lambda_t \sum_{i=1}^8 C_i^{(\prime)} Q_i^{(\prime)}
	- \lambda_u \sum_{i=1}^2 C_i^{(\prime)} (Q_i^{(\prime)} - Q_i^{u(\prime)}) \right.\\
	& \phantom{= \frac{4G_F}{\sqrt{2}} \Big[}
	\left.
	+\, V_{uq}^\ast V_{cb} \, \sum_{i=1}^2 C_i^{(\prime)} Q_i^{cu(\prime)} 
	+ V_{cq}^\ast V_{ub} \, \sum_{i=1}^2 C_i^{(\prime)} Q_i^{uc(\prime)} 
	\right]
	+ \mbox{h.c.}\,,
\end{split}
\label{eq:db1_hamiltonian}
\end{equation}
where the CKM structures are defined as $\lambda_i \equiv V_{iq}^* V_{ib} $ and the light down-type quark index $q\in\{d,s\}$ on the operators has been suppressed. The primed operators denote the right-handed operators which have a vanishing Wilson coefficient in the Standard Model. The sums in \Cref{eq:db1_hamiltonian} are understood over both primed and unprimed quantities. The operators are defined as
\begin{eqnarray}
	Q_1^{(\prime)}   &=& (\bar{q}_{L,R} \gamma_{\mu} T^a c_{L,R})\;(\bar{c}_{L,R}   \ \gamma^{\mu} T^a b_{L,R})\,,\nonumber\\
	Q_2^{(\prime)}   &=& (\bar{q}_{L,R} \gamma_{\mu}     c_{L,R})\; (\bar{c}_{L,R}     \gamma^{\mu}     b_{L,R})\,,\nonumber\\
	Q_3^{(\prime)}   &=& (\bar{q}_{L,R} \gamma_{\mu}     b_{L,R}) \;\sum_{q^\prime} (\bar{q}^\prime\gamma^{\mu}     q^\prime)\,,\nonumber\\
	Q_4^{(\prime)}   &=& (\bar{q}_{L,R} \gamma_{\mu} T^a b_{L,R}) \;\sum_{q^\prime} (\bar{q}^\prime\gamma^{\mu} T^a q^\prime)\,,\nonumber\\
	Q_5^{(\prime)}   &=& (\bar{q}_{L,R} \gamma_{\mu_1}\gamma_{\mu_2}\gamma_{\mu_3} b_{L,R})\;
                  \sum_{q^\prime} (\bar{q}^\prime \gamma^{\mu_1} \gamma^{\mu_2}\gamma^{\mu_3}     q^\prime)\,,\nonumber\\
	Q_6^{(\prime)}   &=& (\bar{q}_{L,R} \gamma_{\mu_1}\gamma_{\mu_2}\gamma_{\mu_3} T^a b_{L,R})\;
                  \sum_{q^\prime} (\bar{q}^\prime \gamma^{\mu_1}\gamma^{\mu_2}\gamma^{\mu_3} T^a q^\prime)\,,\nonumber\\
    Q_7^{(\prime)} &=& \frac{e}{16\pi^2} \, m_b \, (\bar{q}_{L,R} \sigma^{\mu\nu} b_{R,L}) \, F_{\mu\nu}\,,\nonumber\\
	Q_8^{(\prime)}   &=& -\frac{g_s}{16\pi^2} \, m_b \, (\bar{q}_{L,R} \sigma^{\mu \nu} T^a b_{R,L}) \, G_{\mu\nu}^a\,, \nonumber\\
	Q^{u(\prime)}_1 &=& (\bar{q}_{L,R} \gamma_{\mu} T^a u_{L,R})\;(\bar{u}_{L,R}     \gamma^{\mu} T^a b_{L,R})\,,\nonumber \\
	Q^{u(\prime)}_2 &=& (\bar{q}_{L,R} \gamma_{\mu}     u_{L,R})\;(\bar{u}_{L,R}     \gamma^{\mu}     b_{L,R})\,,\nonumber\\
	Q^{cu(\prime)}_1 &=& (\bar{q}_{L,R} \gamma_{\mu} T^a u_{L,R})\;(\bar{c}_{L,R}     \gamma^{\mu} T^a b_{L,R})\,,\nonumber \\
	Q^{cu(\prime)}_2 &=& (\bar{q}_{L,R} \gamma_{\mu}     u_{L,R})\;(\bar{c}_{L,R}     \gamma^{\mu}     b_{L,R})\,,\nonumber\\
	Q^{uc(\prime)}_1 &=& (\bar{q}_{L,R} \gamma_{\mu} T^a c_{L,R})\;(\bar{u}_{L,R}     \gamma^{\mu} T^a b_{L,R})\,,\nonumber \\
	Q^{uc(\prime)}_2 &=& (\bar{q}_{L,R} \gamma_{\mu}     c_{L,R})\;(\bar{u}_{L,R}     \gamma^{\mu}     b_{L,R})\,.
\end{eqnarray}
This is the so-called Chetyrkin-Misiak-M\"unz (CMM) basis, which has the appealing feature of avoiding $\gamma_5$ in closed loops \cite{Chetyrkin:1997gb}.

In the following we will discuss a generic class of new physics models which yield a non-vanishing contribution only to the Wilson coefficient $C_4^\prime$ at a high-energy scale $M_\text{NP}$. Specific models producing non-vanishing contributions to only $C_{4,7,8}^\prime$ are presented in \Cref{sec:uv_completion}. Note that at the high scale $M_\text{NP}$ all unprimed Wilson coefficients are zero because they are generated at a lower scale, at which the top quark and the $W$ boson are integrated out.

To determine the effect of a new physics model on physical observables, we need to obtain the corresponding Wilson coefficients at the scale $\mu_b \sim m_b$, where the low-energy operator matrix elements are evaluated. This evolution from $M_\text{NP}$ to $\mu_b$ is done in two steps: First, we employ renormalisation group running with six free quark flavours down to the scale $\mu_{tW}$, where the top quark and the $W$ boson are integrated out. The resulting operators are then evolved down to the scale $\mu_b$ with five free quark flavours. For the running we use the leading-order (LO) renormalisation group (RG) equation for the Wilson coefficients
\begin{equation}
     \vec{C}^T(\mu_1) = \vec{C}^T(\mu_2) \,\exp\left[- \frac{ \mathsf{\gamma}_0}{2\beta_0} \ln\left(\frac{\alpha_s(\mu_1)}{\alpha_s(\mu_2)}\right)  \right],
     \label{eq:running}
\end{equation}
where $\gamma_0$ is the one-loop anomalous dimension matrix and the QCD beta function is given by
\begin{equation}
    \beta_0 = \frac{11}{3} C_A - \frac43 T_F f\,,
\end{equation}
where $C_A=N_c$ and $C_F=(N_c^2-1)/(2N_c)$ are the quadratic Casimirs of the adjoint and fundamental representations, respectively, $f$ is the number of active flavours and $T_F=1/2$ is the Dynkin index of the fundamental representation. The anomalous dimension matrix is the same for both the primed and unprimed sets of operators, and for the effective \dbo{} operators in the CMM basis this can be found in Refs.~\cite{Chetyrkin:1997gb, Gambino:2003zm}. At leading order, we can use the one-loop anomalous dimension $\gamma_0$ and the exponentiated form of the operator running as given in \Cref{eq:running}.

In a first approach, we can treat the scales as roughly equal, $M_\text{NP}\sim \mu_{tW}$, integrating out the heavy Standard Model and new particles at the same scale. This yields only the additional non-zero Wilson coefficient $C_4^\prime$ at the scale $\mu_{tW}$.

If instead we assume a scale hierarchy $M_{\mathrm{NP}} \gg \mu_{tW}$, we need to take into account the operator running of the primed basis, where we sum $\ln (M_{\mathrm{NP}}/\mu_{tW})$ with the RG. The running from $M_\text{NP}$ to $\mu_{tW}$ will render the other primed Wilson coefficients non-zero at the scale $\mu_{tW}$, but not the unprimed coefficients because the different chiralities do not mix. We  compare the results found for these two cases and find good agreement.

In either case, the RG evolution from $\mu_{tW}$ down to $m_b$ is the same as the well-known Standard Model case with five free quark flavours, but it is extended by another set of operators that couple to right-handed quarks and do not mix with the Standard Model operators. We can then match the amplitude from the insertion of two \dbo{} operators to local \dbt{} operators and determine the effect on $\Gamma_{12}^q$ as described in \Cref{sec:gamma12}. 

\subsection[\texorpdfstring{${|\Delta B| =2}$}{|Delta B| = 2} Hamiltonian and \texorpdfstring{$M_{12}^q$}{M12q}]{\texorpdfstring{$\mathbf{|\Delta B| =2}$}{|Delta B| = 2} Hamiltonian and \texorpdfstring{$\mathbf{M_{12}^q}$}{M12q}}
\label{sec:dbt_hamiltonian}

Any UV theory that gives rise to an effective \dbo{} operator $Q_4^\prime$ will also contribute to the effective \dbt{} Hamiltonian at $\mu_{tW}$ and hence $M_{12}^q$, as we will show in the following. We need the \dbt{} Hamiltonian
\begin{equation}
    \mathcal{H}_{\textrm{eff}}^{|\Delta B|=2} = \frac{G_F^2}{16 \pi^2} m_W^2 \lambda_t^2 \left(C_Q Q + C_1^{LR} Q_1^{LR} + C_2^{LR} Q_2^{LR} + C_Q^{RR} Q^{RR} \right) + \mbox{h.c.}\,,
    \label{eq:db2_hamiltonian}
\end{equation}
with the effective \dbt{} operators given by \cite{Buras:2000if}
\begin{align}
    Q &= 4 \big(\bar{q}_L \gamma^\mu b_L\big) \,\big(\bar{q}_L \gamma_\mu b_L\big)\,,\\
    Q_1^{LR} &= 4 \big(\bar{q}_L \gamma^\mu  b_L\big) \,\big(\bar{q}_R \gamma_\mu  b_R\big)\,,\\
    Q_2^{LR} &= 4 \big(\bar{q}_L b_R\big) \,\big(\bar{q}_R b_L\big)\,,\\
    Q^{RR} &= 4 \big(\bar{q}_R \gamma^\mu b_R\big) \,\big(\bar{q}_R \gamma_\mu b_R\big)\,,
\end{align}
where the operator $Q$ captures the Standard Model contribution that couples only to left-handed quarks while the new operators $Q_{1,2}^{LR}$ stem from the interplay of Standard Model and new physics contributions. 
$Q^{RR}$ encompasses new physics effects which only couple to right-handed quarks. In the following we will consider new physics that only produces a non-vanishing Wilson coefficient $C_4^\prime$ and refer to \Cref{sec:uv_completion} for a discussion of a UV model that generates effective operators $C_{4,7,8}^\prime$. 
Model-independent contributions to the \dbt{} Hamiltonian at $\mu_{tW}$ from heavy new physics appear due to two separate effects: the mixing of \dbo{} and \dbt{} operators under renormalisation group evolution and from matching  interference diagrams of an effective \dbo{} operator with heavy Standard Model particles.

\begin{figure}[t]
\centering
\includegraphics[width=0.7\textwidth]{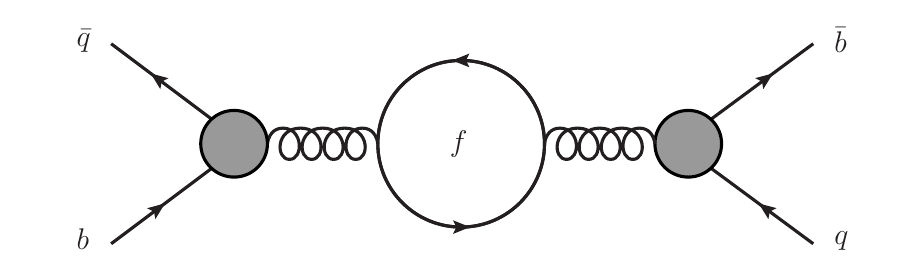}
\caption{This diagram contributes to the Wilson coefficient $C_Q^{RR}$ when SM and BSM are integrated out simultaneously. The shaded vertices represent a BSM loop that generates a chromoelectric operator. The diagram gives rise to a negligible $m_b^2/m_t^2$ supressed contribution.
}\label{fig:bsm_bsm_uli}
\end{figure}

Similar to the contributions to the \dbo{} Hamiltonian presented in \Cref{sec:dbo_hamiltonian}, we will first consider the case where the scales are similar, $M_\text{NP}\sim \mu_{tW}$, so we integrate out both the Standard Model heavy particles and the new physics at the same scale. 
In the case where the new physics only contributes to the chromoelectric operator, there is a contribution to $C_Q^{RR}$ from the insertion diagram shown in \Cref{fig:bsm_bsm_uli}. This contribution is suppressed by $m_b^2/m_t^2$ and negligible. 
There is also a mixed contribution to $C_Q^{LR}$ from an insertion of the chromoelectric vertex with a Standard Model loop, which is similarly suppressed by a factor of $m_b^2/m_W^2$. 
Hence, we expect the model-independent contributions to the \dbt{} Hamiltonian, and therefore to $M_{12}$, to be small. In specific UV completions there will be contributions matching directly onto \dbt{} operators, e.g.~from box diagrams, see \Cref{sec:uv_completion}.

\begin{figure}[t]
\centering
\begin{subfigure}{.5\textwidth}
\centering
\includegraphics[width=0.9\textwidth]{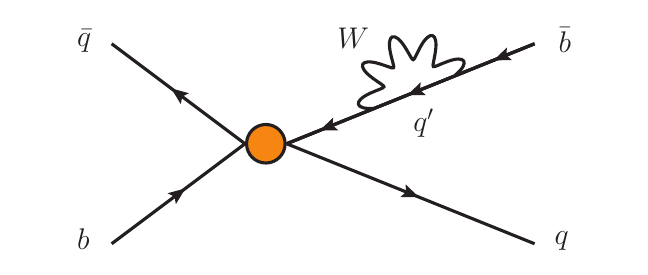}
\end{subfigure}%
\begin{subfigure}{.5\textwidth}
\centering
\includegraphics[width=0.9\textwidth]{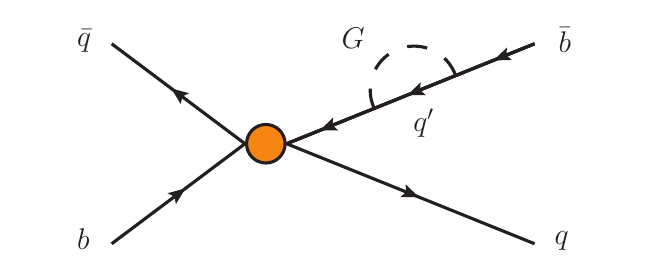}
\end{subfigure}
\begin{subfigure}{.5\textwidth}
\centering
\includegraphics[width=0.9\textwidth]{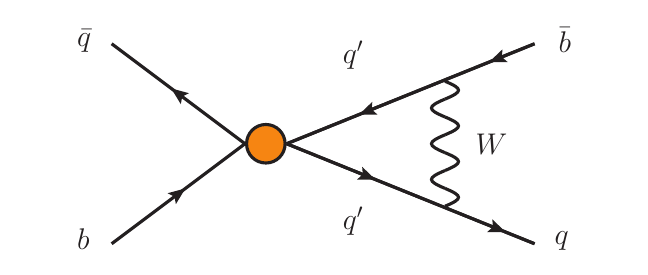}
\end{subfigure}%
\begin{subfigure}{.5\textwidth}
\centering
\includegraphics[width=0.9\textwidth]{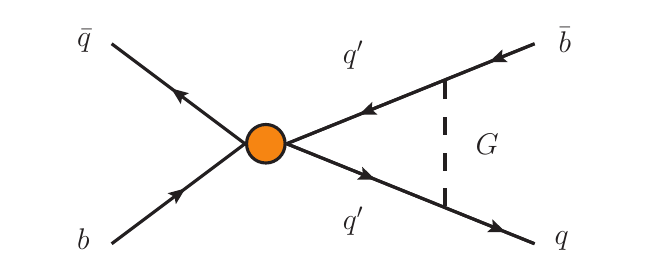}
\end{subfigure}
\begin{subfigure}{.5\textwidth}
\centering
\includegraphics[width=0.9\textwidth]{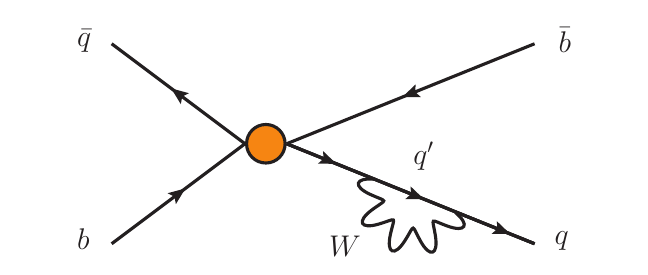}
\end{subfigure}%
\begin{subfigure}{.5\textwidth}
\centering
\includegraphics[width=0.9\textwidth]{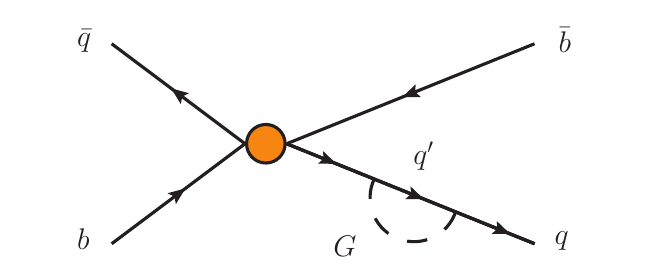}
\end{subfigure}
\caption{There are three types of diagrams that arise in the interference of the effective \dbo{} four-quark operators with Standard Model bosons and contribute to the effective \dbt{} Hamiltonian below $\mu_{tW}$. The orange operator insertion is in general $Q^\prime_{3-6}$, but at the high scale $M_\text{NP}$ only the operator $Q^\prime_4$ has a non-vanishing coefficient.}\label{fig:bsm_SM_WG}
\end{figure}

If instead we consider the case where $M_\text{NP} \gg \mu_{tW}$, the operator running will generate non-zero \dbt{} Wilson coefficients from the generic non-vanishing contribution to $C_4^\prime(M_\text{NP})$. These contributions occur because the \dbo{} operators generated by new physics give rise to interference diagrams with a Standard Model $W$ mediated contribution as shown in \Cref{fig:bsm_SM_WG}. Note that this feature does not involve the Standard Model \dbo{} operators because they are only generated after integrating out the top quark and the $W$ boson. Additionally there will be a new contribution to the \dbt{} Hamiltonian from integrating out a Standard Model loop in diagrams as shown in \Cref{fig:bsm_SM_WG} with new physics \dbo{} operators $Q_{5,6}^\prime$ generated through the running of $C_4^\prime$.

To show how the running generates \dbt{} operators from the BSM \dbo{} operators, we need to calculate the counterterms necessary to renormalise the interference diagrams of \Cref{fig:bsm_SM_WG}. It is sufficient to consider the operators $Q_5^{\prime}$ and $Q_6^{\prime}$ whose diagrams are enhanced by a factor of $m_t^2/m_W^2$ whereas contributions from the effective operators $Q_3^{\prime}$, $Q_4^{\prime}$, and $Q_8^{q\prime}$ are strongly suppressed because they are proportional to $m_b^2/m_W^2$. Calculating the diagrams in \Cref{fig:bsm_SM_WG} requires counterterms proportional to $Q_{1,2}^{LR}$. The pattern of mixing between the \dbo{} and \dbt{} operators appears in the anomalous dimension matrix as
\begin{equation}
    \gamma^{(0)} = \begin{pmatrix} \gamma^{(0)}_{\dbo} & \gamma^{(0)}_\text{mix}\\ 0 & \gamma^{(0)}_{\dbt} \end{pmatrix}\,,
\end{equation}
where $\gamma^{(0)}_\text{mix}$ generates the Wilson coefficients of the \dbt{} operators from the RG evolution of \dbo{} Wilson coefficients. Note that this phenomenon appears because the $W$ boson is still present after integrating out the heavy BSM particles.

Since the large logarithm $\ln( M_{\mathrm{NP}}/\mu_{tW})$ appears as $\alpha_s^n \ln^{n+1} (M_{\mathrm{NP}}/\mu_{tW})$ in higher orders, we need to rescale the \dbt{} operators accordingly and set up our renormalisation group equation in a different basis. Following Refs.~\cite{Gilman:1979bc,Herrlich:1996vf}, we redefine the \dbt{} Hamiltonian for the time being as
\begin{equation}
    \mathcal{H}_{\textrm{eff}}^{|\Delta B|=2} \supset \frac{G_F^2}{16 \pi^2} m_W^2 \lambda_t^2 \left(C_1^{ct} Q_1^{ct} +C_2^{ct} Q_2^{ct}  \right)+ \mbox{h.c.}\,,
\end{equation}
where
\begin{equation}
     Q_{1,2}^{ct} = \frac{m_t^2}{m_W^2 g_s^2 \mu^{2\epsilon}}  Q_{1,2}^{LR}\,,
     \label{eq:counterterm_operator}
\end{equation}
and the original matching coefficients $C_{1,2}^{LR}$ can be obtained through simple rescaling after the running. Note that the factor of $\mu^{-2\epsilon}$ arises from the substitution of $g_{s,\text{ bare}} = Z_{g_s} g_s \mu^\epsilon$. The rescaling by $m_t^2/m_W^2$ is necessary such that the renormalisation constants do not depend on masses. From calculating the $1/\epsilon$ poles of the diagrams in \Cref{fig:bsm_SM_WG}, where dimensional regularistion with $d=4-2\epsilon$ is used, we obtain
\begin{align}
\mathsf{Z}_{5, Q_1^{ct}}^{(1,1)} &= -24\,,\\
\mathsf{Z}_{6, Q_1^{ct}}^{(1,1)} &= \frac{12}{N_c} = 4\,,\\
\mathsf{Z}_{5, Q_2^{ct}}^{(1,1)} &= 0\,,\\
\mathsf{Z}_{6, Q_2^{ct}}^{(1,1)} &= 24\,,
\end{align}
where the superscript $(1,1)$ refers to the one-loop renormalisation constants in
\begin{equation}
\mathsf{Z} = \mathds{1} + \frac{\alpha_s}{4\pi} \frac{1}{\epsilon}\, \mathsf{Z}^{(1,1)} + \mathcal{O}\left(\alpha_s^2\right)\,.
\end{equation}
All renormalisation constants $\mathsf{Z}_{Q_{1,2}^{ct},i}$ with $i \in \{1,\dots,8\}$ vanish. 

It is now possible to obtain the one-loop anomalous dimension for the new operator basis including $Q_{1,2}^{ct}$ as well as the \dbo{} operators with right-handed quarks. Writing
\begin{equation}
    \gamma =\frac{\alpha_s }{4\pi}\, \gamma^{(0)}  + \mathcal{O}\left(\alpha_s^2 \right)\,,
\end{equation}
the one-loop renormalisation constants are related to the anomalous dimension matrix as $\gamma^{(0)}  = 2 \mathsf{Z}^{(1,1)}$.
The one-loop anomalous dimension of $Q_{1,2}^{ct}$ is
\begin{equation}
\gamma_{ct}^{(0)} = \gamma_{QQ}^{(0)} + 2\gamma^{(0)}_m - 2  \beta_0 = \begin{pmatrix}
        -4 + \frac43 f & \quad 6 + \frac43 f \\ -6 + \frac43 f & \quad -22 + \frac43 f
    \end{pmatrix}\,,
\end{equation}
where $f$ is the number of free quark flavours and $2\gamma^{(0)}_m - 2  \beta_0 $ stems from the rescaling in \Cref{eq:counterterm_operator}. The one-loop anomalous dimension matrix $\gamma_{QQ}^{(0)}$ of the mixed chirality operators $Q_{1,2}^{LR}$ reads
\begin{equation}
    \gamma_{QQ}^{(0)} = \begin{pmatrix}
        2 & 12\\ 0 & -16
    \end{pmatrix}\,,
\end{equation}
which agrees with Ref.~\cite{Buras:2000if}.

The full one-loop anomalous dimension for the set of operators $\{Q_1^\prime, \dots, Q_8^\prime, Q_1^{ct}, Q_2^{ct}\}$ is given by
\begin{equation}
\gamma^{(0)} = \begin{pmatrix}
-4 & \frac83 & 0 & -\frac29 & 0 & 0 & -\frac{116}{243} & \frac{167}{324} & 0 &0 \\
12 & 0 &0 & \frac43 & 0 & 0 & \frac{232}{81} & \frac{38}{27} & 0&0\\
0 & 0 & 0 & - \frac{52}{3} & 0 & 2 & \frac{32}{81} & \frac{184}{27} & 0&0\\
0 & 0 & - \frac{40}{9} & -\frac{160}{9} + \frac{4 f}{3} & \frac49 & \frac56 & -\frac{340}{243} +\frac{16 f}{81} & -\frac{427}{162} - \frac{37 f}{108} & 0&0\\
0 & 0 & 0 & -\frac{256}{3} & 0 & 20 & -\frac{928}{81} & \frac{4384}{27} + 18 f & -48&0\\
0 & 0 & -\frac{256}{9} & -\frac{544}{9} + \frac{40 f}{3} & \frac{40}{9} & -\frac23 & -\frac{4072}{243} +\frac{160 f}{81}  & -\frac{3812}{81} + \frac{110f}{27} & 8 & 48\\
0 & 0 & 0 & 0 & 0 & 0 & \frac{32}{3} & 0 & 0&0\\
0 & 0 & 0 & 0 & 0 & 0 & -\frac{32}{9} & \frac{28}{3} & 0&0\\
0 & 0 & 0 & 0 & 0 & 0 & 0 & 0 & -4 + \frac{4 f}{3} & 6 + \frac{4 f}{3} \\
0 & 0 & 0 & 0 & 0 & 0 & 0 & 0 & -6 + \frac{4 f}{3} & -22 + \frac{4 f}{3}
\end{pmatrix},\label{eq:anom_dim_bsm_1l}
\end{equation}
where $N_c = 3$. The top $8\times 8$ sub-matrix is consistent with the renormalisation constants given in Ref.~\cite{Gambino:2003zm}. Note that the operators $Q^\prime_{7,8}$ are given in Ref.~\cite{Gambino:2003zm} with a factor of $\frac{4\pi}{\alpha_s}$, so the anomalous dimension of these operators is shifted by one order in $\alpha_s$. Moreover, the diagonal terms of $Q^\prime_{7,8}$ get an additional term of $2 \beta_0$ compared to Ref.~\cite{Gambino:2003zm}.

The running contribution to the Wilson coefficients of the operators $Q_{1,2}^{LR}$ at the scale $\mu_{tW}$ can now be calculated by using the operator running from Eq.~\eqref{eq:running} in the basis with the counterterm operators $Q_{1,2}^{ct}$ and then rescaling the Wilson coefficients of the counterterm operators to $C_{1,2}^{LR}$.

As mentioned previously, there is also a matching contribution to $C_{1,2}^{LR}$ as the running generates all penguin operators $Q_{3-6}^\prime$ as well as $Q_8^\prime$ at the scale $\mu_{tW}$. Computing the diagrams in \Cref{fig:bsm_SM_WG}, we see that the contributions from $C_{3,4,8}^\prime$ are suppressed by $m_b^2/m_t^2$ compared to the Standard Model Wilson coefficients and can be neglected, but the contributions from $C_{5,6}^\prime$ scales the same as SM and should be taken into account.

\section{\texorpdfstring{$\mathbf{B_q-\bar{B}_q}$ mixing observables with heavy new physics}{Bq--Bqbar mixing observables with heavy new physics}}
In this section we discuss the two quantities characterising the mixing between $B_q$ and $\bar{B}_q$ mesons in the context of the general BSM effective $\abs{\Delta B} = 1$ Hamiltonian.

\subsection[\texorpdfstring{${\Gamma_{12}^q}$}{Gamma12q}]{\texorpdfstring{$\mathbf{\Gamma_{12}^q}$}{Gamma12q}}
\label{sec:gamma12}
Within the heavy-quark expansion (HQE) the transition operator with double insertion of the effective $\abs{\Delta B} = 1$ Hamiltonian is matched onto a number of $\abs{\Delta B} = 2$ operators \cite{Lenz:2006hd}, given by $\left\{Q,Q_1^{LR},Q_2^{LR},Q^{RR}\right\}$, complemented by two additional operators
\begin{align}
    \label{eq:deltaB2transitiontildeoperators}
    \tilde{Q}_S &= 4 \left(\bar{q}_{L,i} b_{R,j} \right) \left(\bar{q}_{L,j} b_{R,i} \right) \notag \,, \\
    \tilde{Q}_S^{RR} &= 4 \left(\bar{q}_{R,i} b_{L,j} \right) \left(\bar{q}_{R,j} b_{L,i} \right) \,.
\end{align}
In terms of the $\abs{\Delta B} = 2$ transition operator, the off-diagonal matrix element $\Gamma_{12}^q$ is expressed as \cite{Gerlach:2021xtb}
\begin{alignat}{1}\label{eq:gamma12q}
    \Gamma_{12}^q = \frac{G_F^2 m_b^2}{12 \pi} \frac{1}{2M_{B_q}} &\left[H^{LL} \left(z\right) \mel**{B_q}{Q}{\bar{B}_q} + \tilde{H}_S^{LL} \left(z\right) \mel**{B_q}{\tilde{Q}_S}{\bar{B}_q} \right. \notag \\
    &\left. + H_1^{LR} \left(z\right) \mel**{B_q}{Q_1^{LR}}{\bar{B}_q} + H_2^{LR} \left(z\right) \mel**{B_q}{Q_2^{LR}}{\bar{B}_q} \right. \notag \\
    &\left. + H^{RR} \left(z\right) \mel**{B_q}{Q^{RR}}{\bar{B}_q} + \tilde{H}_S^{RR} \left(z\right) \mel**{B_q}{\tilde{Q}_S^{RR}}{\bar{B}_q} \right. \notag \\
    &\left. + \mathcal{O}\left(\frac{1}{m_b}\right)\right]\,,
\end{alignat}
with $z = m_c^2/m_b^2$.
In \Cref{eq:gamma12q} the first line denotes the SM contributions from two insertions of left-handed currents, while the second and third lines contain contributions from the mixed SM--NP and NP--NP operators, respectively.
Each of the short-distance coefficient functions can be written in terms of the different CKM factors as
\begin{equation}
    H_i^{XY} \left(z\right) = -\lambda_c^2 H_i^{XY,cc} \left(z\right) - 2 \lambda_u \lambda_c H_i^{XY,uc} \left(z\right) - \lambda_u^2 H_i^{XY,uu} \left(z\right) \,, \qquad X,Y = L,R \,.
\end{equation}
They are obtained from a double insertion of the effective $\abs{\Delta B} = 1$ Hamiltonian in a matching calculation and can be expressed through its coefficients as
\begin{align}
    H_i^{LL,qq^\prime} \left(z\right) &= \sum_{i,j=1,\ldots,6,8} C_i C_j p_{ij,LL}^{qq^\prime} \left(z\right) \equiv \sum_{i,j=1,\ldots,6,8} C_i C_j p_{ij}^{qq^\prime} \left(z\right) \,, \label{eq:HLLdecomposition} \\
    H_i^{LR,qq^\prime} \left(z\right) &= \sum_{i,j=1,\ldots,6,8} C_i C_j^\prime p_{ij,LR}^{qq^\prime} \left(z\right) \label{eq:HLRdecomposition} \,, \\
    H_i^{RR,qq^\prime} \left(z\right) &= \sum_{i=1,\ldots,6,8} C_i^\prime C_j^\prime p_{ij,RR}^{qq^\prime} \left(z\right) \label{eq:HRRdecomposition} \,.
\end{align}
Each of the loop functions $p_{k} \left(z\right)$ has a perturbative expansion in $\alpha_s$.
For the Standard Model, i.e.\ for $H_i^{LL}$, the functions $p_{ij}^{qq^\prime} \left(z\right)$ have been computed to higher orders, see e.g.\ Refs.\ \cite{Beneke:1996gn,Beneke:1998sy,Ciuchini:2003ww,Beneke:2003az,Lenz:2006hd,Asatrian:2017qaz,Asatrian:2020zxa,Gerlach:2021xtb,Gerlach:2022wgb,Gerlach:2022hoj,Reeck:2024iwk}.
In principle, the coefficient functions $H_i^{LR}$ and $H_i^{RR}$ require a new matching calculation; however, for the purposes of this analysis all necessary functions can be obtained from the ones appearing in the SM.
Typically, the matrix elements appearing in \Cref{eq:gamma12q} are taken at a scale $\mu \sim m_b$; therefore, in \Cref{eq:HLLdecomposition,eq:HLRdecomposition,eq:HRRdecomposition} all Wilson coefficients of the $\abs{\Delta B} = 1$ Hamiltonian, $C_i^{(\prime)}$, have to be evolved down to that scale as well.

\subsection[\texorpdfstring{${M_{12}^q}$}{M12q}]{\texorpdfstring{$\mathbf{M_{12}^q}$}{M12q}}
\label{sec:m12}
A generic theory of new physics contributes to the mass difference, $M_{12}^q$, in two ways.
Firstly, box diagrams with BSM particles in the loop yield a direct contribution to the Wilson coefficient of the $\abs{\Delta B} = 2 $ Hamiltonian.
Secondly, if the NP particles are significantly heavier than the top quark and are appropriately integrated out separately, the evolution of the Wilson coefficients of the effective $\abs{\Delta B} = 1$ Hamiltonian down to the scale $\mu \sim m_t$ affects the Wilson coefficient of the $\abs{\Delta B} = 2$ Hamiltonian at the top-quark scale as well, see the discussion in \Cref{sec:dbt_hamiltonian}.
The matrix element $M_{12}^q$ is given by
\begin{align}\label{eq:M12q}
    M_{12}^q = & \, \frac{G_F^2 M_W^2 \lambda_t^2}{16 \pi^2} \frac{1}{2M_{B_q}} \left[C_Q \left(\mu_t\right) \mel**{B_q}{Q}{\bar{B}_q} \left(\mu_t\right) + C_1^{LR} \left(\mu_t\right) \mel**{B_q}{Q_1^{LR}}{\bar{B}_q} \left(\mu_t\right) \right. \notag \\
    & \qquad \qquad \qquad \left. + C_2^{LR} \left(\mu_t\right) \mel**{B_q}{Q_2^{LR}}{\bar{B}_q} \left(\mu_t\right) + C_Q^{RR} \left(\mu_t\right) \mel**{B_q}{Q^{RR}}{\bar{B}_q} \left(\mu_t\right) \right] \notag \\
    = & \, M_{12,\mathrm{SM}}^q + \frac{G_F^2 M_W^2 \lambda_t^2}{16 \pi^2} \frac{1}{2M_{B_q}} \left[ C_1^{LR} \mel**{B_q}{Q_1^{LR}}{\bar{B}_q}  + C_2^{LR} \left(\mu_t\right) \mel**{B_q}{Q_2^{LR}}{\bar{B}_q}\right. \notag\\
    & \qquad \qquad \qquad \left. + C_Q^{RR} \mel**{B_q}{Q^{RR}}{\bar{B}_q} \right] \,.
\end{align}
The Wilson coefficients $C_i$ and effective operators $Q_i$ both depend on the light quark flavour $q$, which has been suppressed in the interest of notation. 
In \Cref{eq:M12q} the coefficients and matrix elements are taken at a scale $\mu_t \sim m_t$, therefore $C_{1,2}^{LR}$ and $C_Q^{RR}$ will in general also contain effects from $C_i^\prime \left(M_{\mathrm{NP}}\right)$.
The matrix element $\mel**{B_q}{Q^{RR}}{\bar{B}_q}$ is identical to $\mel**{B_q}{Q}{\bar{B}_q}$ since parity is conserved in QCD.
All of these matrix elements have been computed in four-flavour lattice QCD by the HPQCD collaboration in Ref.~\cite{Dowdall:2019bea} in the form of bag parameters, $\mel**{B_q}{O_i}{\bar{B}q}\left(\mu\right) \equiv f_{B_q}^2 M_{B_q}^2 B_{B_q}^i \left(\mu\right)$, see \Cref{tab:latticeinputmatrixelements}.

\begin{table}[t]
    \centering
    \begin{tabular}{c|ccccc}
    \toprule
        & $B_{B_q}^1 \left(\overline{m}_b\right)$ & $B_{B_q}^2 \left(\overline{m}_b\right)$ & $B_{B_q}^3 \left(\overline{m}_b\right)$ & $B_{B_q}^4 \left(\overline{m}_b\right)$ & $B_{B_q}^5 \left(\overline{m}_b\right)$ \\
        \midrule
        $B_s$ & 2.168(93) & -2.18(10) & 0.436(29) & 3.65(15) & 1.945(76) \\
        $B_d$ & 2.15(11) & -2.06(11) & 0.400(30) & 3.82(18) & 2.015(92) \\
        \bottomrule
    \end{tabular}
    \caption{Input bag parameters determined on the lattice by the HPQCD collaboration in the SUSY operator basis \cite{Dowdall:2019bea}. The translation to our operator basis follows by standard Fierz transformations.}
    \label{tab:latticeinputmatrixelements}
\end{table}

\section{Phenomenology of generic new physics}
\label{sec:pheno_generic}
In the following we will discuss the impact of new physics in the effective $\abs{\Delta B} = 1$ Hamiltonian on flavour observables in the beauty sector.
We will restrict ourselves to the scenario in which at the NP scale $M_{\mathrm{NP}}$ the only non-vanishing Wilson coefficient is $C_4^\prime$, or $C_{ce}^{q\,R}$ by virtue of \Cref{eq:eom}, and that there are no direct contributions to the observables through Feynman diagrams in the UV theory.
Before showing the results in \Cref{subsec:resultsC4primetheory}, we first discuss the relevant observables in the following subsections.

\subsection{Constraints from rare exclusive decays\label{subsec:raredecays}} 
In contrast to the double insertion realised in $\abs{\Delta B} = 2$ transitions, exclusive decays with the quark-level transition $b \to q \,q^\prime \,\bar{q}^\prime$, $q = d,s$, offer a direct possibility of probing the $\abs{\Delta B} = 1$ Hamiltonian and $C_4^\prime$.
Charmless decays without a large tree amplitude proceed mainly through QCD penguin operators and are therefore especially sensitive due to their small SM amplitudes.
We compute the branching fractions in the framework of QCD factorisation (QCDf) \cite{Beneke:1999br,Beneke:2000ry,Beneke:2001ev,Beneke:2003zv}, with the appropriate change of basis \cite{Chetyrkin:1996vx}.
Primed operators have the same matrix elements as their unprimed SM counterparts, apart from a minus sign for final states of two pseudoscalar mesons.
These predictions have limited precision mostly due to power corrections, in particular weak annihilation contributions.
Following Ref.~\cite{Beneke:2003zv} we parameterise the divergent weak-annihilation integral as $X_A = (1 + \rho_A \, e^{i \varphi_A}) \log(m_B / \Lambda_h)$ and sample 7 points $\rho_A \, e^{i \varphi_A}$ as $\{0,1,e^{i\pi/3},e^{2i\pi/3},\ldots,e^{5i\pi/3} \}$.
A value of $C_4^\prime$ is considered allowed if the corresponding branching fraction is compatible with the experimental measurement \cite{ParticleDataGroup:2026mpi} for at least one of the 7 sampled weak-annihilation points.
For the light-cone distribution amplitudes (LCDAs) we assume a $\delta$-distribution centered at $x = 1/2$, i.e.\ we assume both partons of the emitted light meson to have the same fraction of the total momentum.
In order to account for systematic uncertainties related to the treatment of LCDAs as well as further sources such as scale dependence and form factors we take a conservative approach and inflate the experimental $3\sigma $ upper limit $\mathcal{B}_\mathrm{max}$ to $1.5 \, \mathcal{B}_\mathrm{max}$ and require the $C_4^\prime$-dependent branching ratio to be smaller.
At the lower end of the interval, we allow the branching ratio to extend to zero because a smaller branching ratio than in the SM arises from interference between the BSM and SM amplitudes.
With all of these simplifications, some decay modes exclude the point $C_4^\prime = 0$ because our approach underestimates the uncertainty in cases of cancellations and make data appear inconsistent with the SM.
We do not use these points in our analysis, since they cannot exclude new physics.

\subsection[\texorpdfstring{$\mathbf{B_d - \bar{B}_d}$}{Bd--Bdbar} system]{\texorpdfstring{$\mathbf{B_d - \bar{B}_d}$}{Bd--Bdbar} system}
\label{subsec:Bd_system_pheno}
The relevant observables in the $B_d$--$\bar{B}_d$ system are $\dm_d$, $\arg M_{12}^d$, the width difference $\dg_d$ as well as the flavour-specific CP asymmetry, $a_{\mathrm{fs}}^d$, introduced in \Cref{eq:definitionmixingobservables}.
For $\dm_d$ and $\arg M_{12}^d$, the magnitude and angle have been determined by the HFLAV collaboration in Ref.~\cite{HeavyFlavorAveragingGroupHFLAV:2024ctg} as
\begin{align}
    \dm_d &= \SI[separate-uncertainty = true]{0.5065\pm0.0019}{\per\pico\second} \label{eq:DeltaMdexpval} \,, \\
    \sin 2 \beta &= 0.708 \pm 0.011 \label{eq:sin2betadexpval} \,.
\end{align}
These values correspond to a tiny region in the complex $M_{12}^d$ plane.
The SM predictions for $\dm_d$ and $\sin (2\beta)$ are taken from 
the global CKMfitter analysis \cite{Charles:2004jd} omitting 
the measurements of the corresponding quantities from the fit to the CKM elements. 
This procedure can accomodate NP contributions to $M_{12}^{\rm SM}$.
The $3\sigma$ confidence intervals read:
\begin{align}\label{eq:M12dSMCKMfitter}
\dm_d^{\mathrm{SM}} &= \SI[separate-uncertainty = true]{0.533(74:79)}{\per\pico\second} \,, \\
\sin2\beta_{\mathrm{SM}} &= 0.757_{-0.062}^{+0.034} \,.
\end{align}
These values determine the region in the complex $M_{12}^d$ plane allowed in the SM; 
the experimental errors are negligible compared to the uncertainties in \Cref{eq:M12dSMCKMfitter}.
By requiring that magnitude and phase of $M_{12,\mathrm{SM}}^d + M_{12,\mathrm{NP}}^d$ comply with the experimental values for $\dm_d$ and $\sin 2\beta$ we can constrain the complex Wilson coefficient $C_4^\prime \left(M_{\mathrm{NP}}\right)$.

For the width difference we take the measured values \cite{HeavyFlavorAveragingGroupHFLAV:2024ctg,DELPHI:2002aou,BaBar:2003mas,BaBar:2004nzq,Higuchi:2012kx,LHCb:2014qsd,ATLAS:2016mln,CMS:2017ygm,ALEPH:2000kte,ALEPH:1996geg,DELPHI:1995hxy,DELPHI:1995pkz,DELPHI:1996dkh,DELPHI:2003hqy,L3:1998pnf,OPAL:1995bfe,OPAL:1998msi,OPAL:2000qeg,SLD:1997wak,CDF:1998pvs,CDF:2002ixx,CDF:2010ibe,D0:2008nly,D0:2012hfl,D0:2014ycx,BaBar:2001mmd,BaBar:2002nat,BaBar:2002jxa,BaBar:2002war,BaBar:2005laz,Belle:2004hwe,ATLAS:2012cvl,LHCb:2014bqh,Belle-II:2023bps}
\begin{align}\label{eq:DeltaGammadexpval}
    x_{d} &\equiv \frac{\dg_d}{\Gamma_d} = 0.001 \pm 0.010 \,, \\
    \tau_{B_d} &= \SI[separate-uncertainty=true]{1.511(3)}{\pico\second} \,,
\end{align}
and combine them to obtain an experimental value for $\dg_d$.
Similarly to $\dm_d$, respectively $M_{12,\mathrm{SM}}^d$, we require that $\Gamma_{12}^d = \Gamma_{12,\mathrm{SM}}^d + \Gamma_{12,\mathrm{NP}}^d$ produces a width difference $\dg_d$ consistent with the experimental value.
Our input for $\Gamma_{12,\mathrm{SM}}^d$ corresponds to
\begin{equation}
    \dg_d^{\mathrm{SM}} = \SI{2.15e-3}{\per\pico\second}\,,
\end{equation}
for which we assign a relative uncertainty of $21\,\%$, see Ref.~\cite{Nierste:2025muk}.\footnote{Note that $\frac{\dg^{\mathrm{SM}}_d}{\dm^{\mathrm{SM}}_d} \approx \frac{\dm^{\mathrm{SM}}_s}{\dm^{\mathrm{SM}}_s}.$}

Finally, the flavour-specific CP asymmetry in the $B_d$--$\bar{B}_d$ system has been measured as \cite{HeavyFlavorAveragingGroupHFLAV:2024ctg,CLEO:2000sdf,CLEO:2001exw,BaBar:2013xng,BaBar:2014bbb,Belle:2005cou,D0:2012idx,LHCb:2014dcj,D0:2013ohp,OPAL:1997tfr,OPAL:1998msi,ALEPH:2000las}
\begin{equation}\label{eq:Bdafsexpval}
    a_{\mathrm{fs}}^d = \left(-21 \pm 17\right) \cdot 10^{-4} \,. 
\end{equation}
The SM prediction reads \cite{Nierste:2025muk}
\begin{align}
    a_{\mathrm{fs}}^{d\, \rm SM} &=  -(5.19\pm 0.30) \cdot 10^{-4} \,.
\end{align}

A comment is in order here: The SM predictions for $\dg_d/\dm_d$ and $a_{\mathrm{fs}}^d$ are obtained from
the calculation of $\Gamma_{12}^{d\,\rm SM}/M_{12}^{d\, \rm SM}$.
 To further predict $\dg_{d}^{\rm SM}$, Refs.~\cite{Gerlach:2022hoj,Nierste:2025muk} multiply 
 $\dg_{d}^{\rm SM}/\dm_{d}^{\rm SM}$ found from the real part of this ratio with the 
\emph{experimental}\ value of $\dm_d$ and thereby assume that the SM describes \emph{both} $\Gamma_{12}^d$ and $M_{12}^d$ correctly.
For a study of NP effects in $\dg_d$ the appropriate prediction of $\dg_{d}^{\rm SM}$ should therefore instead multiply 
$\dg_{d}^{\mathrm{SM}}/\dm_{d}^{\mathrm{SM}}$ with the value in \eq{eq:M12dSMCKMfitter}.\footnote{If one makes the stronger assumption that all three quantities 
$\dm_d$, $\dm_s$, and $\dg_s$ are free from NP contributions, $\dg_d^{\rm SM}$ can be predicted with an uncertainty of $6\,\%$ from the measured values of $\dm_d$, $\dm_s$, and $\dg_s$ \cite{Nierste:2025muk}.} 

In the case of $a_{\mathrm{fs}}^d$ one should ideally permit NP simultaneously in  $\Gamma_{12}^d$ and $M_{12}^d$ \cite{Bobeth:2011st}. However, the measurements in \eqsand{eq:DeltaMdexpval}{eq:sin2betadexpval}  
constrain the size of NP in $M_{12}^d$ to a level which is irrelevant in view of the  large  experimental error 
in $\dg_d$. Similar arguments apply to the $B_s$ system, where, however, the larger theoretical uncertainty of the SM prediction of the precisely measured $\dg_s$ matters instead.

\subsection[\texorpdfstring{$\mathbf{B_s - \bar{B}_s}$}{Bs--Bsbar} system]{\texorpdfstring{$\mathbf{B_s - \bar{B}_s}$}{Bs--Bsbar} system}\label{subsec:Bs_system_pheno}
In the $B_s$--$\bar{B}_s$ system we use the analogous set of observables as in the $B_d$--$\bar{B}_d$ system.
Concerning $M_{12,\mathrm{SM}}^s$, recent theory determinations of $\dm_s$ have uncertainties in the range between $3.5\, \%$ \cite{Albrecht:2024oyn} and $6.5 \,\%$ \cite{DiLuzio:2019jyq}.
We use the central value,
\begin{equation}
    \dm^{\mathrm{SM}}_s = \SI{18.19}{\per\pico\second} \,,
\end{equation}
obtained with the value for $V_{cb}$ measured in inclusive decays.
For fixed $V_{cb}$, we assume a relative uncertainty of $5\,\%$ in $\dm_s$.
However, in our analysis we allow for the option that the exclusive value of $V_{cb}$ is the correct one, implying a smaller value of $\Delta M_{\mathrm{SM}}^s$.
In summary, the allowed range is given by $\dm_s / \dm_s^{\mathrm{SM}} \in \left[0.95,1.25\right]$.
We will discuss in \Cref{subsec:resultsC4primetheory} that for our effective $\abs{\Delta B} = 1$ Hamiltonian the constraints from $M_{12}^s$ are weaker than those from other observables, so that a slightly different interval than $\left[0.95, 1.25\right]$ does not affect the allowed region for $C_4^\prime$ in the complex plane.
On the experimental side, we use \cite{Charles:2004jd,HeavyFlavorAveragingGroupHFLAV:2024ctg,CDF:2006imy,LHCb:2011vae,LHCb:2013fep,LHCb:2013lrq,LHCb:2014iah,LHCb:2023sim,CMS:2024ihd,LHCb:2020qag,LHCb:2021moh}
\begin{align}
    \dm_s &= \SI[separate-uncertainty=true]{17.766(6)}{\per\pico\second} \,, \\
    \sin 2 \beta_s &= 0.03757_{-0.00054}^{+0.00057} \,,
\end{align}
where we neglect the tiny experimental uncertainty of $\dm_s$.
Our input for $\Gamma_{12,\mathrm{SM}}^s$ corresponds to
\begin{equation}\label{eq:DeltaGammasSM}
    \dg^{\mathrm{SM}}_s = \SI{0.079}{\per\pico\second} \,,
\end{equation}
with a relative uncertainty of $19\,\%$ \cite{Nierste:2025muk}, whereas we use the experimental value \cite{HeavyFlavorAveragingGroupHFLAV:2024ctg,CDF:2012nqr,D0:2011ymu,ATLAS:2014nmm,ATLAS:2016pno,ATLAS:2020lbz,CMS:2015asi,CMS:2024ihd,LHCb:2014iah,LHCb:2017hbp,LHCb:2023sim,LHCb:2021wte,LHCb:2016tuh}
\begin{equation}
    \dg_s = \SI[separate-uncertainty=true]{0.076(4)}{\per\pico\second} \,.
\end{equation}
Finally, the CP asymmetry has been determined experimentally as \cite{HeavyFlavorAveragingGroupHFLAV:2024ctg,LHCb:2016ssr,D0:2012hft,D0:2013ohp}
\begin{equation}
    a_{\mathrm{fs}}^s = \left(-6 \pm 28\right) \cdot 10^{-4} \,.
\end{equation}

\subsection[\texorpdfstring{${\tau \left(B_s\right)/\tau\left(B_d\right)}$}{tau(Bs)/tau(Bd)}]{\texorpdfstring{$\mathbf{\tau \left(B_s\right)/\tau\left(B_d\right)}$}{tau(Bs)/tau(Bd)}}
\begin{figure}[tb]
\begin{subfigure}{.5\textwidth}
\centering
\includegraphics[width=0.9\textwidth]{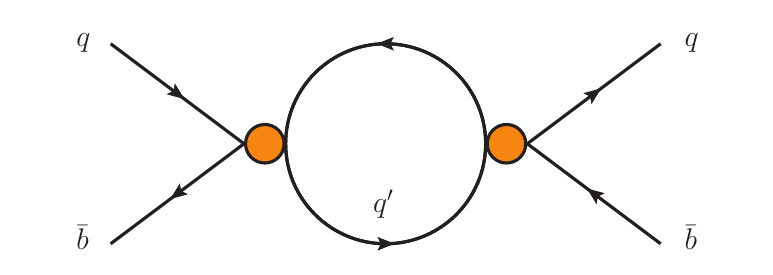}
\end{subfigure}%
\begin{subfigure}{.5\textwidth}
\centering
\includegraphics[width=0.9\textwidth]{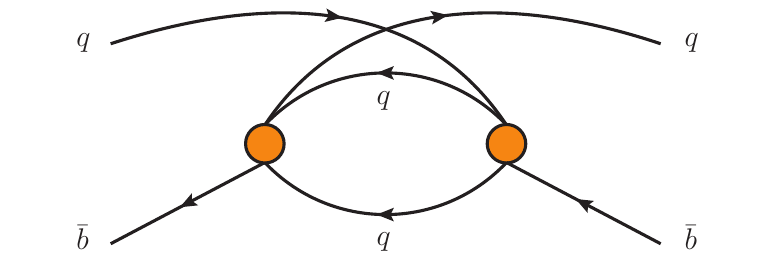}
\end{subfigure}
\caption{There are two relevant Feynman diagrams when calculating the effect from $\abs{C_4^\prime}^2$ on the lifetime ratio $\tau\left(B_s\right) / \tau\left(B_d\right)$. The diagram on the left is the Weak Annihilation contribution while the diagram on the right is the Pauli Interference contribution to the $B_q$ lifetime. The effective operator in orange is $\left(Q_4^\prime\right)^{(\dagger)}$ and the quark flavour $q^\prime$ is any one of the four quark flavours $\{u,d,c,s\}$. }\label{fig:tau}
\end{figure}

The lifetime ratio $\tau\left(B_s\right) / \tau\left(B_d\right)$ is sensitive to new physics in the current-current and penguin coefficients of the $\abs{\Delta B} = 1$ Hamiltonian, see e.g.~Ref.~\cite{Keum:1998fd}.
In our analysis we allow for right-handed NP contributions entering the Wilson coefficient $C_4^{\prime}$, in addition to the SM penguin coefficients $C_{3,\ldots,6,8}$, keeping also the quadratic terms proportional to $\abs{C_4^\prime}^2$.
The relevant short-distance coefficients at leading order in QCD can be obtained from those in Ref.~\cite{Keum:1998fd} in addition to the penguin-penguin contributions proportional to $\abs{C_4^\prime}^2$ shown in \Cref{fig:tau}, which are consistent with the known coefficient functions for $B_q$ mixing \cite{Gerlach:2022jmy}.

If the BSM contributions to the operator $Q_4^{\prime,q}$ do not obey the same hierarchy as the CKM factors in the SM, the ratio $\tau\left(B_s\right) / \tau\left(B_d\right)$ depends on both $C_4^{\prime,s}$ and $C_4^{\prime,d}$.
For the analysis of the $q=s$ case we therefore assume $C_4^{\prime,d} = 0$, and for the analysis of the $q=d$ case we assume $C_4^{\prime,s}$ = 0, in order to obtain constraints in only one complex variable.
However, the constraint from the ratio $\tau\left(B_s\right) / \tau\left(B_d\right)$ is only relevant in the $q=s$ case.

For the numerical analysis, we use the leading-order SM prediction \cite{Egner:2024lay}
\begin{equation}
    \left. \frac{\tau\left(B_s\right)}{\tau\left(B_d\right)} - 1\right|_{\mathrm{SM}} = 0.0132_{-0.0072}^{+0.0070}
\end{equation}
and the experimental value \cite{HeavyFlavorAveragingGroupHFLAV:2024ctg,ALEPH:2000kte,ALEPH:1996geg,DELPHI:1995hxy,DELPHI:1995pkz,DELPHI:1996dkh,DELPHI:2003hqy,L3:1998pnf,OPAL:1995bfe,OPAL:1998msi,OPAL:2000qeg,SLD:1997wak,CDF:1998pvs,CDF:2002ixx,CDF:2010ibe,D0:2008nly,D0:2012hfl,D0:2014ycx,BaBar:2001mmd,BaBar:2002nat,BaBar:2002jxa,BaBar:2002war,BaBar:2005laz,Belle:2004hwe,ATLAS:2012cvl,LHCb:2014qsd,LHCb:2014bqh,Belle-II:2023bps,ALEPH:1997rqk,DELPHI:2000aij,OPAL:1997zgk,ALEPH:1996moc,CDF:1998htf,DELPHI:2000gjz,OPAL:1997ufs,CDF:2011utg,LHCb:2013cca,LHCb:2014wet,LHCb:2017knt,CDF:1997axv,D0:2004jzq,CMS:2017ygm,LHCb:2021vsc,LHCb:2021awg,CMS:2022mgd,ATLAS:2023trk,ALEPH:2000cjd,LHCb:2012zwr,LHCb:2016crj,LHCb:2022aql,LHCb:2013dzm,CMS:2024cjq,CDF:2011kjt,D0:2016nbv,LHCb:2013odx,LHCb:2019sgv}
\begin{equation}
    \frac{\tau\left(B_s\right)}{\tau\left(B_d\right)} - 1 = 0.0017 \pm 0.0034 \,.
\end{equation}

\subsection{Results}\label{subsec:resultsC4primetheory}
We begin with the discussion of the inclusive constraints, i.e.\ those from the $B_q - \bar{B}_q$ systems and $\tau(B_s)/\tau(B_d)$.
Here, and in the following, the coefficient $C_4^{\prime,q}$ denotes $C_4^{\prime,q} \left(M_{\mathrm{NP}}\right)$.

New physics models which generate a Wilson coefficient $C_4^\prime$ are not strongly constrained by current inclusive measurements.
Excluding these models is possible through more precise measurements, but it is worth noting that $\dm_q$ gives by far the weakest constraints and is hence unsuitable for the purpose of excluding new physics associated with the chromoelectric operator.

\begin{figure}[t]
    \centering
    \begin{subfigure}[t]{.49\textwidth}
        \centering
        \includegraphics[width=\textwidth]{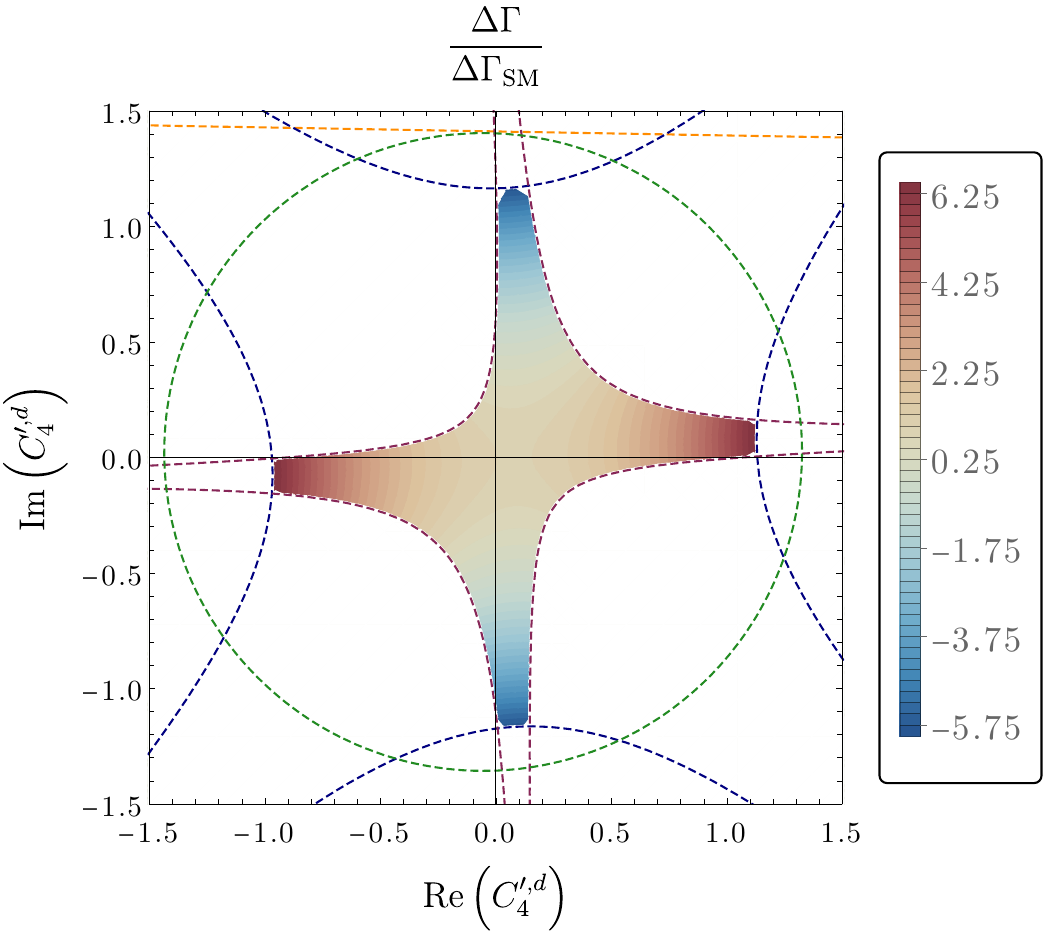}
        \caption{$q=d$.}\label{fig:resultsBdinclusive}
    \end{subfigure}
    \hfill
    \begin{subfigure}[t]{.49\textwidth}
        \centering
        \includegraphics[width=\textwidth]{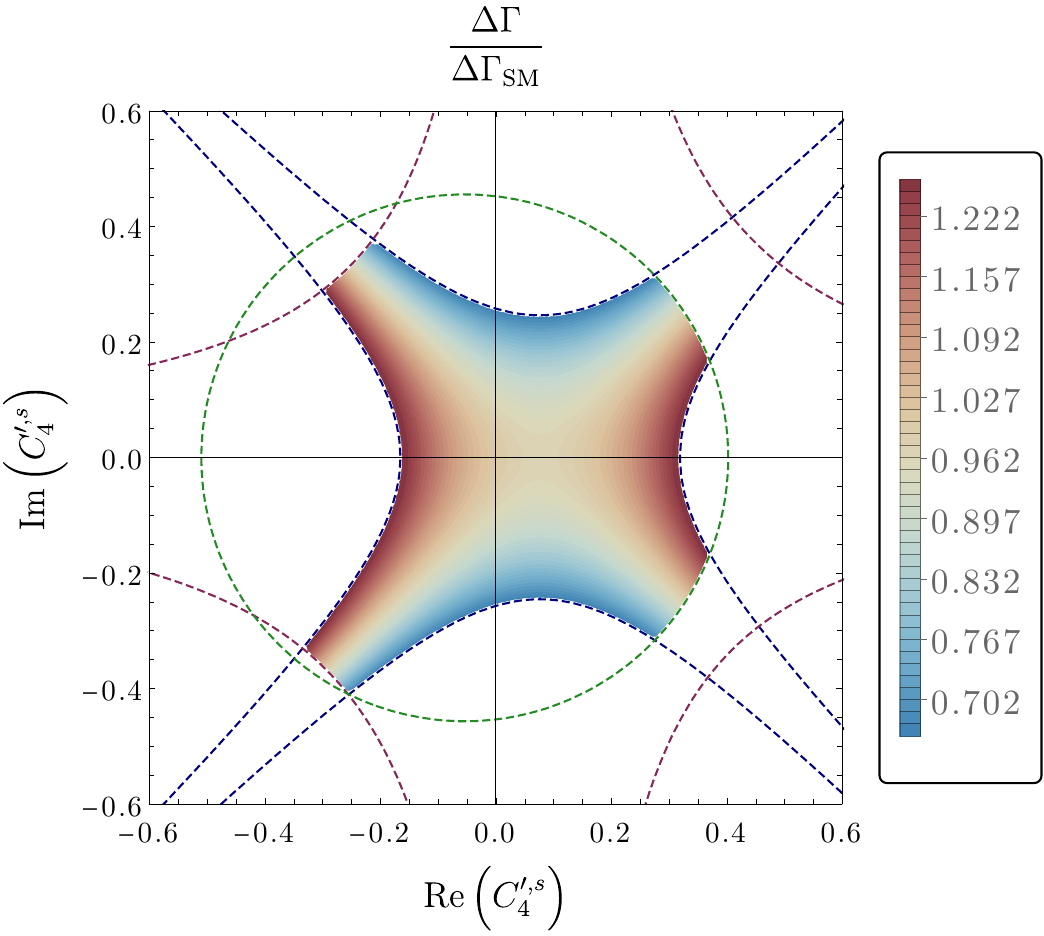}
        \caption{$q=s$.}\label{fig:resultsBsinclusive}
    \end{subfigure}
    \caption{Constraints in the complex $C_4^{\prime,q}$ plane for $q=d$ (left) and $q=s$ (right) for generic new physics entering $C_4^\prime$, assuming a vanishing contribution to $M_{12}^d$ from the box diagram in the UV theory (see text). The colour coding indicates the value of $\dg_q / \dg_q^{\mathrm{SM}}$ at each point in the parameter space; uncoloured regions are excluded. Dashed lines indicate the constraints from $\dg_q$ (blue), $a_{\mathrm{fs}}^q$ (red), $\dm_d$ (orange, only left figure) and $\tau\left(B_s\right) / \tau\left(B_d\right)$ (green); since $\dm_s$ varies only very slightly within these ranges, its constraints are outside of the depicted region. The NP scale has been chosen as $M_{\mathrm{NP}} = \SI{490}{\giga\eV}$. This is at the lower end of the allowed particles masses for the axial-vector model as shown in Fig.~8a in Ref.~\cite{ATLAS:2021kxv}.}
    \label{fig:resultsinclusive}
\end{figure}
We begin with the case $q=d$.
In order to produce exclusion figures, we take the experimental observables with their respective $2\sigma$ confidence intervals.
The allowed parameter space in the complex $C_4^{\prime,d}$ is shown in \Cref{fig:resultsBdinclusive}, where the colour indicates the value of $\dg_d / \dg_d^{\mathrm{SM}}$ for each allowed point $C_4^\prime$.
Here, the most stringent constraints are given by the CP asymmetry, $a_{\mathrm{fs}}^d$, whose experimental value has a much smaller relative uncertainty than $a_{\mathrm{fs}}^s$.
By contrast, the width rate difference $\dg_d$ only cuts off the regions close to the coordinate axes, and is only slightly more constraining than $\tau\left(B_s\right) / \tau\left(B_d\right)$.
Throughout the depicted regions the new physics has a sub-percent impact on $\dm_q$ for both $q=s,d$, and hence the exclusion lines from $M_{12}^d$ are mostly outside the axes ranges.
It is worth mentioning that under the assumption of generic (unrestricted) NP the exclusion limits in the $q=d$ system are dominated by effects quadratic in $C_4^{\prime,d}$, as can be seen in all three visible constraints.
First, $\tau\left(B_s\right) / \tau\left(B_d\right)$ contains a term proportional to $|C_4^{\prime,d}|^2$ which leads to the circular exclusion.
Second, for large $|C_4^{\prime,d}|$ the width difference becomes proportional to $\dg_d \propto \mathrm{Re} ((C_4^{\prime,d})^2) = (\mathrm{Re} (C_4^{\prime,d}))^2 - (\mathrm{Im} (C_4^{\prime,d}))^2$, leading to the ``x''-shaped contour.
Finally, $a_{\mathrm{fs}}^d$ constrains $\mathrm{Im} ((C_4^{\prime,d})^2) = 2 \, \mathrm{Re} (C_4^{\prime,d}) \cdot \mathrm{Im}(C_4^{\prime,d})$, removing all regions from the allowed parameter space that are far from the coordinate axes.

In the $q=s$ case the most stringent constraints come from $\dg_s$, while $a_{\mathrm{fs}}^s$ and $\tau(B_s)/\tau(B_d)$ remove only a small fraction of the remaining parameter space with current experimental values, see \Cref{fig:resultsBsinclusive}.

\begin{figure}[t]
    \centering
    \begin{subfigure}[t]{.49\textwidth}
        \centering
        \includegraphics[width=\textwidth]{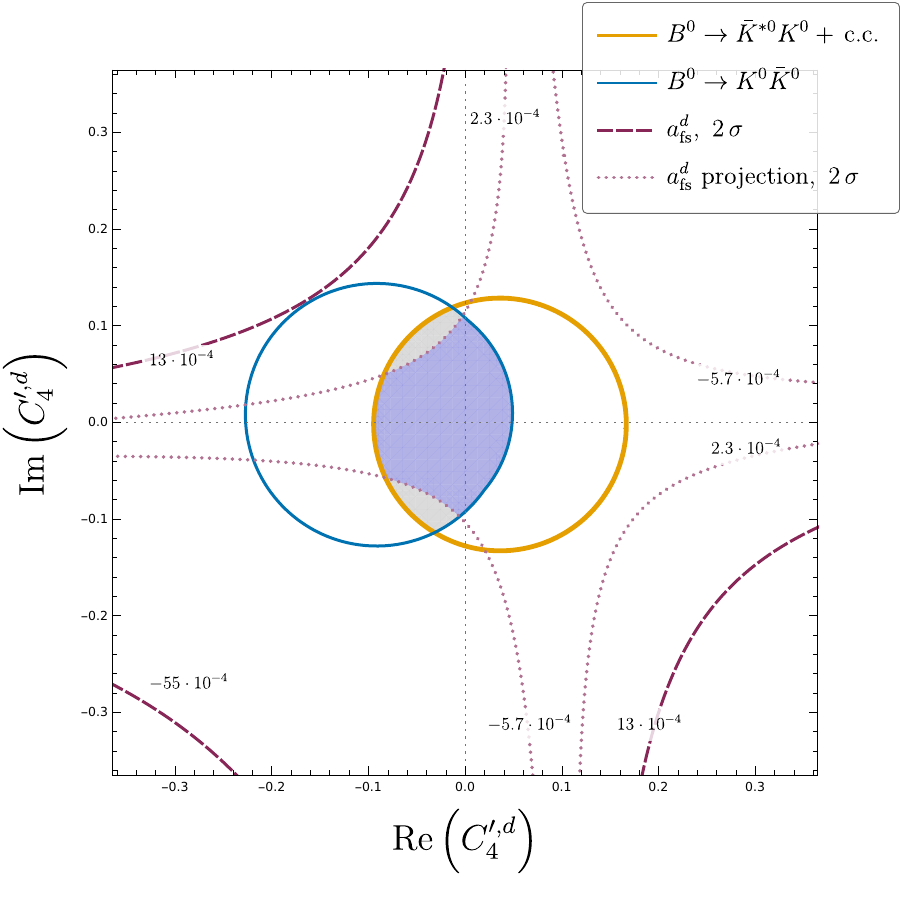}
        \caption{$q=d$.}\label{fig:resultsBdexclusive}
    \end{subfigure}
    \hfill
    \begin{subfigure}[t]{.49\textwidth}
        \centering
        \includegraphics[width=\textwidth]{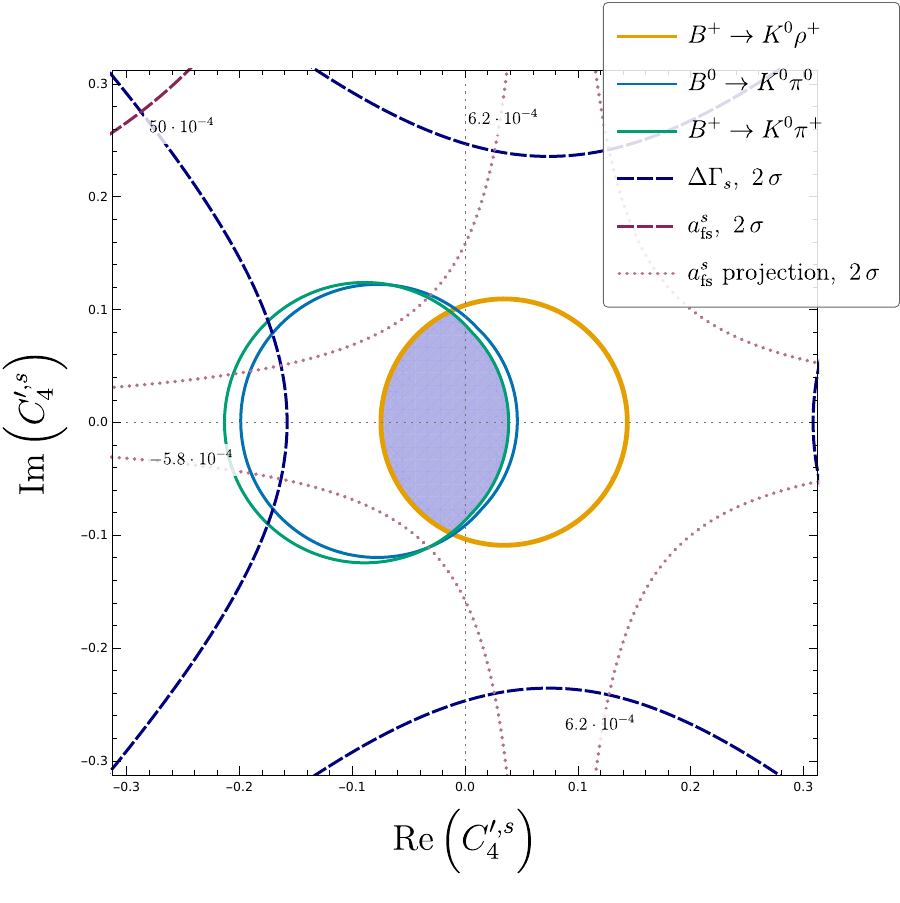}
        \caption{$q=s$.}\label{fig:resultsBsexclusive}
    \end{subfigure}
    \caption{Constraints from exclusive $B$-meson decays in the complex $C_4^{\prime,q}$ plane for $q=d$ (left) and $q=s$ (right) for generic new physics entering $C_4^\prime$. The NP scale has been chosen as $\Lambda_\mathrm{NP} = \SI{490}{\giga\eV}$. Solid lines show the most constraining exclusive decay modes, and their intersection corresponds to the currently allowed parameter space. In both figures the current and projected $a_{\mathrm{fs}}^q$ constraints are shown as dashed and dotted red lines, respectively, labeled with the values of $a_{\mathrm{fs}}^q$ corresponding to the curves. For $q=s$ we also show the current $\dg_s$ constraints as dashed blue lines. The blue region is allowed by all constraints.}
    \label{fig:resultsexclusive}
\end{figure}

For both $q=d$ and $q=s$, considering only inclusive constraints might allow the impression that the bounds $\dg_q$ could be saturated by certain parameters $C_4^\prime$.
This picture however changes once the exclusive decays are taken into account.

In \Cref{fig:resultsBdexclusive}, we show the constraints from the most sensitive exclusive decays, $B^0 \to \bar{K}^* K^0$ and $B^0 \to K^0 \bar{K}^0$ for $q=d$.\footnote{In this figure we have omitted the remaining, less constraining decay modes.}
The allowed parameter space as constrained through these exclusive decays, indicated by the blue shaded region, is much smaller than the region allowed by the mixing and inclusive decay observables.
As an illustration we show the current $a_{\mathrm{fs}}^d$ constraint (the red curve with long dashes) which only enters at the corners of the figure.
Future measurements of $a_{\mathrm{fs}}^d$ are, however, expected to become significantly more precise.
For example, a potential new measurement finding $a_{\mathrm{fs}}^d$ at the SM value with an uncertainty of $\delta a_{\mathrm{fs}}^d = 2 \cdot 10^{-4}$, projected for the LHCb Upgrade II with \SI{300}{\per\femto\barn} \cite{LHCb:2018roe}, would result in the parameter space denoted by the dotted red lines and remove portions of the parameter space that are currently allowed by the exclusive decays.
Taking into account that the uncertainties in exclusive decays are mostly on the theoretical side and of conceptual nature, an improved experimental determination of the much cleaner  $a_{\mathrm{fs}}^d$ would therefore pose an independent and competitive observable constraining new physics.

Concerning $q=s$, we show the constraints from the most constraining exclusive decays in \Cref{fig:resultsBsexclusive}.
The uncertainty for $\dg_s$ is limited by the theory prediction, and therefore we add the current $\dg_s$ to the figure as dashed blue lines rather than a projection.
For $a_{\mathrm{fs}}^s$, where the current constraints are limited by the experimental measurements (see the dashed red line in the upper left corner, a projected sensitivity of $\delta a_{\mathrm{fs}}^s = 3 \cdot 10^{-4}$ \cite{LHCb:2018roe} would result in the dotted red lines assuming the SM value was measured.
While not intersecting the allowed region for $q=s$ we stress that also in this case an observable not plagued by the uncertainties in the theoretical description of exclusive decays can add valuable information.

\section{Ultraviolet completions with an effective chromoelectric operator}
\label{sec:uv_completion}
Generic BSM studies constraining coefficients of
  effective dim-6 operators can severely 
  overestimate the possible impact on physical observables, because
  in UV completions different Wilson coefficients are related to
  each other. In particular, any such theory with imprints on
  \dbo{} coefficients will unavoidably also affect the coefficients of
  \dbt{} operators. It is well known that generic heavy BSM physics
  is much better constrained by $M^q_{12}$ than $\Gamma^q_{12}$:
  If a new particle with mass $M_{\rm NP}$ contributes to a $b\to q$
  transition
  with coupling $\lambda_{bq}$, we may compare the 
  effects of the BSM contributions $M^{q\, \rm NP}_{12}$ and
  $\Gamma^{q\, \rm NP}_{12}$ in normalisation to their SM counterparts. 
  One finds $M^{q\, \rm NP}_{12}/M^{q\, \rm SM}_{12}$ 
  enhanced by a
  factor of $M_{\rm NP}^2/M_W^2$ compared to
  $\Gamma^{q\, \rm NP}_{12}/\Gamma^{q\, \rm SM}_{12}$, because these two
  quantities scale like  $M_W^2/M_{\rm NP}^2$ and $M_W^4/M_{\rm NP}^4$,
  respectively.

  Thus  $\Gamma^{q\, \rm NP}_{12}$ is only an interesting BSM physics
  analyser for theories in which contributions to $M^{q}_{12}$ are
  suppressed. 
  We have already seen in Sec.~\ref{sec:hamiltonians} that the NP contribution involving
  the chromoelectric vertex do have this property. However, any UV
  completion contributing to the coefficient of $Q_{\rm ce}^{d,s\, L,R}$
  will necessary also contribute to \dbt{} Wilson coefficients through
  box diagrams.

In this section we show that we can construct simple theories which produce the desired effective chromoelectric vertex while also giving rise to an effective \dbt{} operator. This is a common features of UV completions that yield effective \dbo{} operators. In most cases this means that the theories are constrained by $M^q_{12}$ and not  $\Gamma^q_{12}$.

\subsection{A generic model with heavy vector-like quarks}
Our model contains heavy vector-like quarks $D_j$, $j=1, 2, 3$ with the quantum numbers of the Standard Model down-type quarks, i.e.~$\left(3, 1, -\frac{1}{3}\right)$ for $SU(3)_c \times SU(2)_L \times U(1)_Y$.

The newly introduced quarks couple to right-handed SM quarks as well as a new complex gauge-singlet Higgs field $\phi^0$. The full Lagrangian is
\begin{align}
\mathcal{L}_\text{toy} &= \bar{D}_j (i \slashed{D} - M_j) D_j + \partial_\mu\phi^{0\dagger} \partial^\mu \phi^0 - M_\phi^2 \lvert\phi^0\rvert^2 + \mathcal{L}_{Dd} + \mathcal{L}_\text{SM},\\
\mathcal{L}_{Dd} &= - \sum_{j=1}^3 \left( y \phi^0 \bar{D}_j d_{R,j} + y^* \phi^{0\dagger} \bar{d}_{R,j} D_j \right)
\end{align}
with $(d_{R,1},d_{R,2},d_{R,3})=(d_R,s_R,b_R)$.
We will assume that $M \equiv M_1 = M_2 \neq M_3$.

\begin{figure}[tb]
\centering
\begin{subfigure}{.5\textwidth}
\centering
\includegraphics[width=0.9\textwidth]{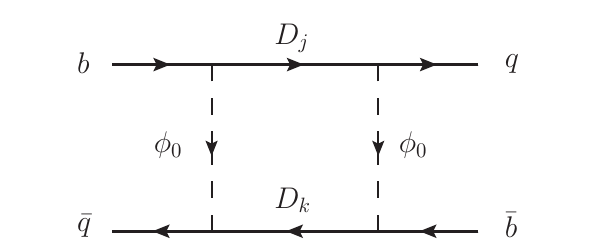}
\end{subfigure}%
\begin{subfigure}{.5\textwidth}
\centering
\includegraphics[width=0.9\textwidth]{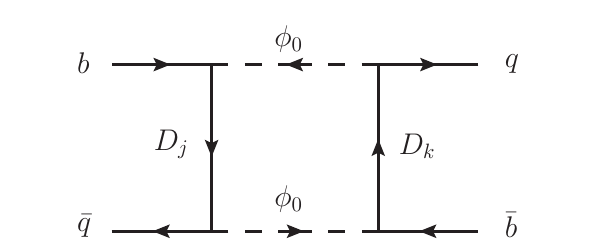}
\end{subfigure}
\caption{Two types of box diagrams in the UV theory contribute to the effective $\dbt$ operator.}\label{fig:bsm_box}
\end{figure}

\begin{figure}[bt]
\centering
\begin{subfigure}{.33\textwidth}
\centering
\includegraphics[width=0.9\textwidth]{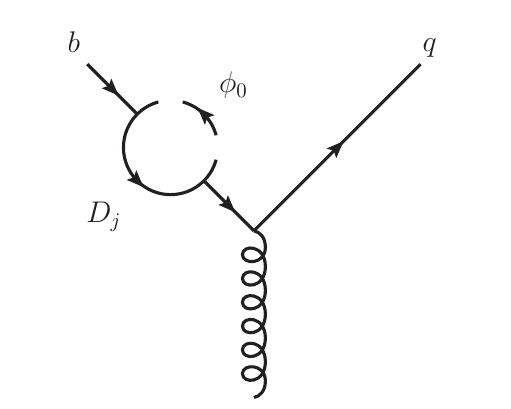}
\end{subfigure}%
\begin{subfigure}{.33\textwidth}
\centering
\includegraphics[width=0.9\textwidth]{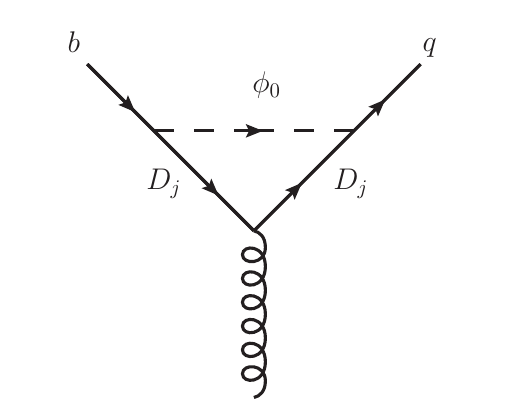}
\end{subfigure}%
\begin{subfigure}{.33\textwidth}
\centering
\includegraphics[width=0.9\textwidth]{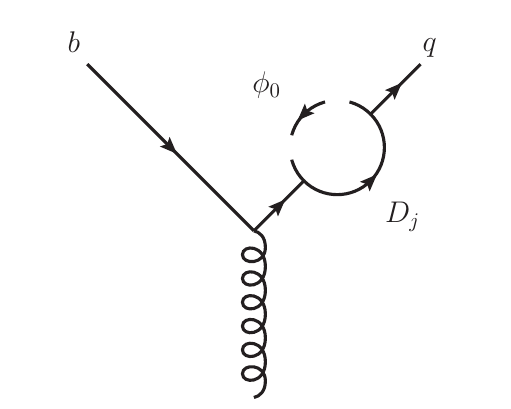}
\end{subfigure}
\caption{A vertex diagram and two types of flavour-changing self-energies in the UV toy model contribute to the effective \dbo{} operators.}\label{fig:bsm_all_vertex}
\end{figure}

After integrating out the heavy new particles at the scale of new physics $M_{\mathrm{NP}}$, the UV model gives rise to effective operators. One of these will give a direct contribution to $M^q_{12}$ because there is a non-zero matching coefficient $C^{RR}(M_{\mathrm{NP}})$ for the $\dbt$ operator $Q^{RR}$ from the diagrams in \Cref{fig:bsm_box}. The second contribution is to the matching coefficients $C_\text{ce}^{\prime}$ of the chromoelectric operator $Q_\text{ce}^{R}$, $C_7^{\prime}$ of the electromagnetic operator $Q_\text{7}^{\prime}$ and $C_8^{\prime}$ of the chromomagnetic operator $Q_8^{\prime}$ from the diagrams in \Cref{fig:bsm_all_vertex}.

The phenomenology of the UV completion outlined in the previous section follows similar steps as described in previous sections for an effective theory with only a chromoelectric operator. The main differences are as follows: There are additional effective operators on the \dbo{} side, namely $Q_7^\prime$ and $Q_8^\prime$, which lead to additional constraints from experiments. Moreover, there is also a direct contribution to the $Q^{RR}$ operator on the \dbt{} side which impacts the constraints from $M_{12}^q$.

In the $B_s$ system, the experimental constraints on $\dm_s$ place stringent bounds on the size of the direct contribution of the UV completion to $M_{12}^s$ via the box diagrams in \Cref{fig:bsm_box}. Therefore, the effect of new physics on $\dg_s$ is also small and unlikely to be detected by measurements.

However, in the $B_d$ system we find a sizeable contribution of the new physics from the UV completion to $\Gamma_{12}^d$ that is not excluded from measurements of $\dm_d$. Proceeding as described in \Cref{subsec:Bd_system_pheno}, we find an allowed value of $\lvert C_4^{\prime d}\rvert \sim \mathcal{O}(10^{-3})$. This leads to a new physics contribution to $a_\text{fs}^d$ of up to $400\%$. However, $\dg_d$ is only changed by around $2\%$. If one manages to obtain a vanishing contribution to $M_{12}^d$ from the UV diagrams, much larger effects on $\dg_d$ are possible, see \Cref{fig:resultsBdinclusive}.

\subsection{Suppression of NP effects in \texorpdfstring{$M_{12}^q$}{M12q}}
\begin{figure}[t]
    \centering
    \centering
    \begin{subfigure}{.5\textwidth}
        \centering
        \includegraphics[width=0.6\textwidth]{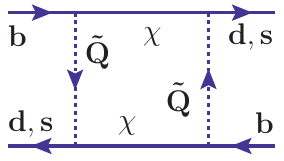}
    \end{subfigure}%
    \begin{subfigure}{.5\textwidth}
        \centering
        \includegraphics[width=0.6\textwidth]{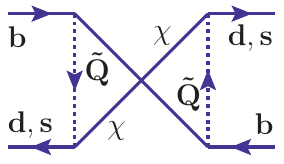}
    \end{subfigure}
    \caption{$\Delta B=2$ transition in the UV model of \eq{eq:majo} featuring a gauge-singlet Majorana fermion $\chi$ and a heavier 
      color-triplet scalar $\widetilde Q$. The two diagrams cancel for $M_\chi\approx M_{\widetilde Q}$, so that the NP contribution to 
       $M_{12}^q$ is suppressed.}
    \label{fig:majo}
\end{figure}
To achieve the desired suppression of NP contributions to $M_{12}^q$ we employ the cancellation mechanism of Ref.~\cite{Crivellin:2010ys,Kitahara:2016otd} between the two box diagrams of \fig{fig:majo}. To this end we introduce a neutral Majorana fermion $\chi$ and a heavy color-triplet scalar $\widetilde Q$ coupling to $b$ and either $s$ or $d$. To avoid constraints involving up-type quarks, we assume only couplings to right-handed quarks. The Lagrangian reads 
\begin{align}
\mathcal{L}_\text{Majo} &= \bar{\chi} (i \slashed{D} - M_\chi) \chi + \partial_\mu \widetilde{Q}^{\alpha \dagger} \partial^\mu \widetilde{Q}^\alpha 
        - M_{\widetilde Q}^2 \, \widetilde{Q}^{\alpha\dagger} \widetilde{Q}^{\alpha} + 
         \mathcal{L}_{\chi \widetilde Q} + \mathcal{L}_\text{SM},\\
\mathcal{L}_{\chi \widetilde Q} &= -  \sum_{q=d,s} \left( y_b \, \bar{\chi} b_R^\alpha \, \widetilde Q^{\alpha \dagger} \, + \, 
                                       y_q \, \bar{\chi} q_R^\alpha \, \widetilde Q^{\alpha \dagger}   \,+\, \mbox{h.c.}\right) 
                                       \label{eq:majo},
\end{align}
where $\alpha$ is a colour index.
We assume that only one of the couplings $y_d$ and $y_s$ is non-zero to avoid constraints from Kaon physics. $\mathcal{L}_\text{Majo}$ is realised 
as a limit of the Minimal Supersymmetric Standard Model: Here $\chi$ is a  bino-like neutralino, $\widetilde Q$ is a right-handed squark  which is a mixture of 
$\tilde b_R$ and $\tilde q_R$, and all other non-SM particles are taken heavy so that they decouple. In the MSSM $y_b$ and $y_q$ are proportional to the hypercharge gauge coupling multiplying  elements of the squark flavour mixing matrix. 
If the masses of $\chi$ and $\widetilde Q$ are equal, the cancellation between the two diagrams of \fig{fig:majo} is almost perfect. When  $M_{\widetilde Q}$ is increased over $M_\chi$, the $\Delta B=2$ amplitude quickly decouples as $(M_{\widetilde Q}^2-M_\chi^2)/M_{\widetilde Q}^4$.  The region $M_\chi\approx M_{\widetilde Q}$ further escapes detection by ATLAS and CMS, because the decay $\widetilde Q \to \chi q $ has a missing-energy signature with a soft  jet 
below the trigger threshold (\lq\lq compressed spectrum\rq\rq). 

The pattern of $|\Delta B|=1$ transitions of $\mathcal{L}_\text{Majo}$ is similar to that of    $\mathcal{L}_\text{toy}$, the $b\to q$ transitions involve a 
gluon coupling to $\widetilde Q$ in a $\chi$-$\widetilde Q$ loop and generate the chromoelectric and chromomagnetic Wilson coefficents. 
In conclusion, it is possible to suppress NP in $M_{12}^q$ in scenarios in which NP enters $|\Delta B|=1$ through the chromoelectric form factor.

\section{Conclusion}
\label{sec:conclusion}
Models of new physics featuring a heavy coloured SU(2) singlet particle can induce effective $b$-$q$-gluon couplings described by  
chromoelectric and chromomagnetic form factors with $q=d$ or $s$, matching on the $|\Delta B|=1$ Wilson coefficients $C_4$ and $C_8$, respectively. The corresponding phenomenology can be studied in a model-independent way.
In this work we have done this for observables sensitive to the chromoelectric form factor with special focus on the width differences in the 
\bbd\ and \bbs\ systems and the CP asymmetries $a_{\rm fs}^q$ in flavour-specific $B_q$ meson decays, which are determined from the decay matrix element $\Gamma_{12}^q$. We have considered NP couplings to right-handed $b$-quarks and 
confronted our model with current experimental constraints on \bbmq, the lifetime ratio $\tau(B_s)/\tau(B_d)$ and exclusive charmless decay modes such as $B^0 \to \bar{K}^{*0} K^0$ and $B^+ \to K^0 \rho^+$.
Our analysis has shown that while currently exclusive decays provide more stringent constraints than the studied inclusive observables, future measurements of $a_{\rm fs}^q$ with larger datasets, as projected e.g.\ in Ref.~\cite{LHCb:2018roe}, are expected to become competitive.
The limitations regarding the theoretical description of these exclusive decays are of a conceptual rather than technical nature, i.e.\ $\Gamma_{12}^q$ is theoretically cleaner than the charmless $B$ decay rates. 

The considered chromoelectric scenario has the important feature that its imprints on the 
mass matrix element $M_{12}^q$, which is well-studied through the mass difference $\dm_q$ and the CP-violating quantity $\sin(2\beta_{(s)})$, are suppressed. 
Therefore the observables related to $\Gamma_{12}^q$ are complementary to the latter. We have then studied two UV completions giving rise to the desired effects.
The first one represents the default case with sizable contributions to $M_{12}^q$ through box diagrams; yet it can nevertheless enhance  $a_{\rm fs}^d$ by up to a factor of 5 without violating constraints from $\Delta m_d$ and $\sin(2\beta)$. The second UV completion employs a known mechanism to suppress contributions to 
$M_{12}^q$, so that no additional constraints compared to the generic effective-hamiltonian analysis emerge. This possibility can be easily implemented in supersymmetric extensions of the Standard Model. 

The studied chromoelectric scenario has allowed us to combine rare decays, \bbmq\ observables and the lifetime ratio $\tau(B_s)/\tau(B_d)$, which are unrelated otherwise. As a result the case for better measurements of $a_{\mathrm{fs}}^q$, $q=d$ or $s$, is strengthened.

\section*{Acknowledgements}
We thank Guido Bell, Thorsten Feldmann, Tobias Huber and Matthias Steinhauser for useful discussions.
This work was funded by the Deutsche Forschungsgemeinschaft (DFG, German Research Foundation) under grant 396021762 --- TRR 257 ``Particle Physics Phenomenology after the Higgs Discovery''.
M.L.\ acknowledges support by the Deutsche Forschungsgemeinschaft (DFG, German Research Foundation) under Germany's Excellence Strategy – Cluster of Excellence ``Color meets Flavor'', EXC 3107 --- Project-ID 533766364.

\bibliographystyle{JHEP-jmf-arxiv}
\bibliography{lit}

\end{document}